\documentclass[ aps,10pt,showpacs,amsmath,amssymb,onecolumn,superscriptaddress,notitlepage,longbibliography,preprintnumbers,pra]{revtex4-2}
\usepackage[T1]{fontenc}
\usepackage[utf8]{inputenc}
\usepackage{lmodern}
\usepackage{amsmath,amssymb,amsthm,mathtools,bm,mathrsfs}
\usepackage{bbm}
\usepackage{microtype}
\usepackage{xcolor}
\usepackage{graphicx}
\usepackage{placeins}
\usepackage{hyperref}
\usepackage[nameinlink,noabbrev]{cleveref}
\usepackage{enumitem}
\hypersetup{colorlinks=true,citecolor=blue,linkcolor=blue,urlcolor=blue}

\newcommand{\Tr}{\operatorname{Tr}}

\newcommand{\Liou}{\mathcal L}
\newcommand{\Ecal}{\mathcal E}
\newcommand{\Bcal}{\mathcal B}
\newcommand{\Ucal}{\mathcal U}
\newcommand{\Zlat}{\mathbb Z}

\newcommand{\poly}{\operatorname{poly}}

\newcommand{\PKU}{School of Computer Science, Center on Frontiers of Computing Studies, Peking University, Beijing 100871, China}
\newcommand{\bnu}{School of Artificial Intelligence, Beijing Normal University, Beijing 100875, China}

\newtheorem{theorem}{Theorem}
\newtheorem{lemma}{Lemma}
\newtheorem{corollary}{Corollary}

\newtheorem{definition}{Definition}

\begin{document}

\title{Classical algorithm for Hamiltonian dynamics with Long-Range interactions}

\author{Junxiang Huang}
\affiliation{\PKU}

\author{Chuan Wang}
\affiliation{\bnu}

\author{Yusen Wu}
\email[Corresponding author: ]{yusen.wu@bnu.edu.cn}
\affiliation{\bnu}

\begin{abstract}
Long-range interactions are ubiquitous in quantum many-body systems, and characterizing their global properties—such as return probabilities and excitation-number generating functions—provides essential insight into the underlying quantum dynamics. Yet simulating these quantities poses a fundamental challenge: long-range interactions induce dense interaction graphs that degrade the efficiency of standard locality-based methods, such as cluster expansions and Lieb-Robinson bounds. Moreover, because these global observables often decay exponentially with system size, estimating them requires relative-precision guarantees, which is substantially more demanding than achieving additive error. To probe the boundary between classical simulability and potential quantum advantage, we present the first efficient classical algorithm for global quantum mean values driven by short-time Hamiltonian dynamics with long-range interactions. The fundamental idea is to decompose the logarithm of the global expectation value into connected local dynamical contributions, and the resulting spanning-tree structure enables efficient sampling. Our classical simulation framework naturally incorporates interleaved product quantum channels and, given a uniform positive lower bound on zero-time local outcome probabilities, supports polynomial-time approximate sampling via next-bit conditional log-ratios. This broadens short-time classical relative estimation to summable long-range models and generalizes tree-based cumulant estimation from thermal states to noncommuting dynamics, with numerical benchmarks on quantum systems up to 128 qubits.
\end{abstract}
\maketitle

\section{Introduction}
\label{sec:intro}
\begin{figure}[t]
\centering\includegraphics[width=.96\linewidth]{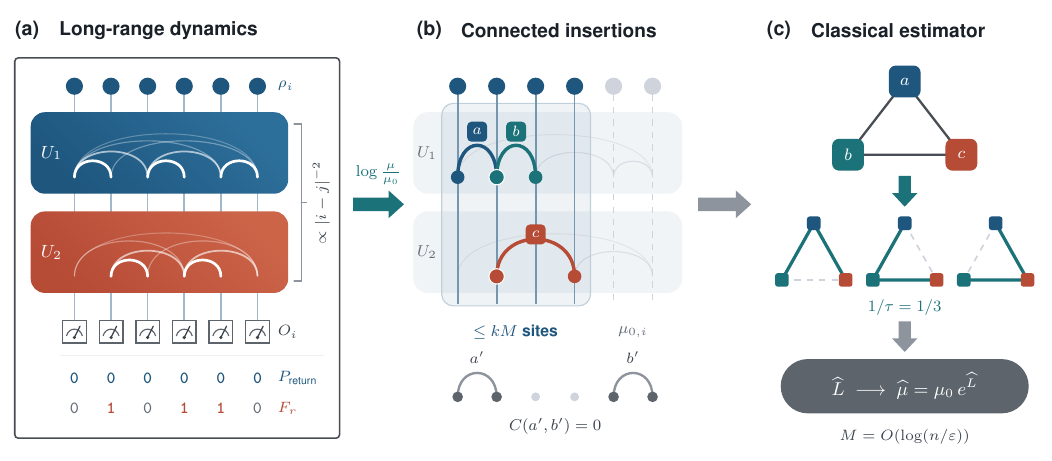}
\caption{Global observables and connected-contribution sampling. (a) A product input $\rho_0=\bigotimes_i\rho_i$ evolves through two ordered long-range Hamiltonian segments $U_1, U_2$ (arcs indicate summable couplings $\propto |i-j|^{-2}$), followed by product readouts $O_i$; for the readout example with initial state $|0^6\rangle$, computational-basis outcomes define the return probability $P_{\mathrm{return}}$ (event $00\cdots 0$) and weighted outcomes define the excitation-number generating function $F_r(t)$. (b) Passing to $\log(\mu/\mu_0)$ eliminates disconnected contributions to the cumulant expansion ($C(a',b')=0$), retaining only connected clusters of ordered insertions ($a,b$ in $U_1$ and $c$ in $U_2$); truncating to order $M$ confines each cluster to at most $kM$ active sites, while untouched sites factorize into local baselines $\mu_{0,i}$. (c) The three pairwise-overlapping insertions form a triangle overlap graph with three spanning trees; inverse tree-count weighting ($1/\tau=1/3$), using the same tree count $\tau$ that enters the cumulant bound, corrects for spanning-tree multiplicity in estimating $\widehat{L}$ at cutoff $M=O(\log(n/\varepsilon))$, from which $\widehat{\mu}=\mu_0\exp(\widehat{L})$ reconstructs the global mean. The six-site system and insertion patterns are schematic.}
\label{fig:overview}
\end{figure}

Long-range interactions arise naturally in a variety of quantum many-body systems~\cite{Defenu2023}. Trapped-ion systems provide a prominent example. The interaction between two spins can be engineered to decay as a power law of their distance with a tunable exponent~\cite{Monroe2021,FossFeig2025}. Recent experimental advances have also made it possible to explore long-range interacting quantum systems at increasingly large scales using neutral atoms~\cite{Browaeys2020,manovitz2025coarsening,manetsch2025tweezer} and ultracold polar molecules~\cite{Cornish2024}. One of the central goals of these experiments is to understand how collective phenomena emerge from the underlying microscopic interactions. To this end, it is often necessary to go beyond the expectation values of local observables and study global quantities that depend on the entire system, as shown in Fig.~\ref{fig:overview}(a). For instance, the probability that a quantum system returns to its initial state after a quantum quench plays a central role in the study of dynamical quantum phase transitions~\cite{Gorin2006,Heyl2013,Heyl2018}. Another example is the full counting statistics of the total number of excitations~\cite{Levitov1993,Esposito2009}, which provides information about fluctuations that cannot be inferred from the average magnetization alone~\cite{JoshiFCS2025,ValliFCS2025}. An interesting feature of these seemingly different quantities is that both the return probability of an initial product state and the generating function of the excitation number can be expressed as expectation values of global product operators. An important subtlety here is that these quantities can be exponentially small in the system size~\cite{CamposVenuti2010}. Given this fact, an approximation with a constant additive error becomes meaningless as the system size increases. We are therefore interested in estimating these quantities to a given relative error. These challenges naturally raise the question of \emph{how efficiently one can compute such expectation values on a classical computer.}

One of the main difficulties in estimating such global observables classically lies in the long-range nature of the interactions. While the locality of interactions plays an important role in the classical simulation of quantum many-body dynamics~\cite{lieb1972finite,vidal2004efficient,osborne2006efficient,Schollwock2011,EisertCramerPlenio2010,schuch2007computational,ge2016area}, long-range interactions can qualitatively change how correlations and entanglement spread throughout the system~\cite{Gong2017,KuwaharaSaito2020LR,Tran2021,Defenu2024}. Moreover, existing results on the classical simulation of shallow quantum circuits~\cite{BravyiGossetMovassagh2021,bravyi2024classical,Coudron2026} and noisy local circuits~\cite{Nelson2026} do not directly apply to our setting, where even an efficient additive approximation to local observables~\cite{wu2024efficient} would not suffice (see Appendix~\ref{app:related}). A particularly promising approach is to directly approximate the logarithm of the quantity of interest using a cluster expansion, an idea that has found considerable success in computing quantum partition functions at high temperatures~\cite{Harrow2020,MannHelmuth2021,MannMinko2024,BravyiThermal2022} and in weakly interacting systems~\cite{SAQMC2026,Chen2025Fermions,MannWaite2026}. Indeed, Wild and Alhambra~\cite{WildAlhambra2023} showed that the Loschmidt amplitude can be efficiently approximated at short times provided that each interaction term overlaps with a constant number of other terms. This assumption is crucial to their algorithm as it ensures that all connected clusters of logarithmic size can be enumerated in polynomial time. For long-range interacting systems, however, each interaction term can overlap with \(\mathcal{O}(n)\) other terms, leading to a quasi-polynomial cost of enumeration even when the cluster expansion converges~\cite{SSA2025}. Yet even when each spin interacts with all the other spins in the system, the total interaction strength per spin can remain bounded. Understanding whether such long-range interactions make quantum dynamics classically hard to simulate is particularly relevant to the advantage of analogue quantum computation, where long-range interactions arise naturally in many experimental platforms. This leads us to the following question: \emph{Can a classical algorithm efficiently compute global expectation values of Hamiltonian dynamics with long-range interactions?}

Here, we answer this question affirmatively by presenting a randomized classical algorithm that combines a connected cumulant expansion with spanning-tree importance sampling. We consider a quantum system initially prepared in a product state $\rho_0$ and evolving under a sequence of $d$ Hamiltonians $H_1,\ldots,H_d$, with evolution operator $U=e^{-it_dH_d}\cdots e^{-it_1H_1}$, where the Hamiltonians need not commute and may contain long-range interactions. Our goal is to compute the expectation value of a general product operator $O$ after the evolution, that is
\begin{align}
\mu=\Tr[O U\rho_0U^\dagger].
\end{align}
We allow $d$ to grow with the system size, provided that the sequence of Hamiltonians and evolution times is explicitly specified. This setting includes many long-range systems, such as successive quantum quenches and periodically driven systems. Our method overcomes each of the obstacles above in three steps. First, passing to the logarithm $\log(\mu/\mu_0)$ relative to the zero-time baseline $\mu_0$ turns relative precision into additive precision while canceling disconnected contributions; truncating the resulting connected cumulant expansion at logarithmic order confines every cluster to logarithmically many active sites, while untouched sites factorize into local baselines [Fig.~\ref{fig:overview}(b)]. Second, instead of deterministically enumerating growing interaction neighborhoods, a sampler draws overlapping terms along a spanning tree according to their coupling weights, so the total weight of candidate extensions from any parent term is bounded by its support size times the total interaction strength accumulated per site even when the number of overlapping terms grows with system size. Inverse tree-count weighting then corrects spanning-tree multiplicity using the same tree count that controls the cumulant bound, after which exponentiation reconstructs the global mean [Fig.~\ref{fig:overview}(c)]. Third, to extend this tree mechanism from thermal equilibrium to real-time dynamics, we prove local norm bounds and factorization for ordered dynamical moments that preserve the physical sequence of all evolution segments, even when general product operators induce nonpositive normalized boundary operators.

Combining these ingredients, we prove that \emph{global product observables can be efficiently estimated to relative precision on a classical computer, provided that the cumulative interaction strength at each site is sufficiently small compared with the local readout normalization.} Our result holds for any explicitly specified sequence of $k$-local Hamiltonians with constant $k$, irrespective of the number of interactions per site. The running time is polynomial in the system size, the input size and the inverse relative error. Importantly, the above condition is independent of the system size as long as the interaction strength per site and the local normalization factors are uniformly bounded. Under these uniform bounds, our algorithm remains efficient for a sufficiently short, size-independent evolution time even when the initial expectation value $\Tr[O\rho_0]$ is exponentially small in the system size. This applies to long-range Hamiltonians with summable interactions as well as all-to-all interacting systems without any underlying geometric structure. Moreover, the number of evolution segments need not be constant. For instance, if we alternate between two noncommuting long-range Hamiltonians for $d$ steps of duration $T/d$ each, the condition on the evolution time depends only on the total duration $T$, irrespective of $d$.

We illustrate the method on a two-segment inverse-square spin model by computing both the return probability and the excitation-number generating function from the same computational-basis measurement [Fig.~\ref{fig:overview}(a)]. Even though both come from the same outcomes, they respond differently to the order of the two evolution segments: reversing the sequence leaves the return probability unchanged, while in a three-site chain the generating function already differs at fourth order in time (with the $t^4$ coefficient of its logarithm shifting by $60$). Independent exact-reference benchmarks further validate the estimator on inverse-square chains up to 12 qubits and uniform all-to-all spin models up to 128 qubits, confirming accurate relative estimation even when the zero-time signal is as small as $2^{-128}$. Beyond noiseless expectation values, the same construction accommodates local product noise channels interleaved between evolution segments and, when zero-time single-site outcome probabilities remain uniformly bounded away from zero, enables polynomial-time approximate output sampling by directly estimating next-bit conditional log-ratios. More broadly, these results refine the boundary of short-time classical simulability: efficient relative estimation of global observables need not rely on a sparse interaction graph, as bounded per-site interaction strength and controlled local normalization can already suffice. By bringing connected cumulant tree methods from thermal equilibrium to noncommuting real-time dynamics with dense long-range interactions, this framework supplies quantitative predictions and rigorous classical benchmarks for emerging quantum simulators.

\section{Theoretical framework and main results}
\label{sec:results}

\subsection{Problem setup and cumulative interaction strength}
\label{sec:problem-setup}
To formalize when bounded per-site interaction strength suffices for polynomial-time relative estimation, we now specify the dynamical model, the normalized logarithmic target, and the local scales that govern convergence. Let $\rho_0=\bigotimes_i\rho_i$ be a product state and $O=\bigotimes_iO_i$ a general complex (possibly non-Hermitian) product operator with $\|O_i\|\le1$ on $n$ qubits. We first consider noiseless evolution through an explicitly listed sequence of $d$ segments with rational durations $t_1,\ldots,t_d\in\mathbb{Q}$,
\[
 U=e^{-it_dH_d}\cdots e^{-it_1H_1},\qquad
 \mu=\Tr[O U\rho_0 U^\dagger],
\]
where each segment Hamiltonian $H_j=\sum_a h_{j,a}$ is an explicitly listed sum of Hermitian terms acting on at most $k$ sites; here the interaction locality $k$ is fixed while the explicit segment count $d$ may grow with $n$. Because the segments may carry unequal durations $t_1,\ldots,t_d$, we introduce a single scalar rescaling parameter $s$ via $U(s)=e^{-ist_dH_d}\cdots e^{-ist_1H_1}$, reducing the multi-segment evolution to a one-variable analytic expansion around the factorized zero-evolution state ($s=0$) that evaluates to the target dynamics at $s=1$. As noted in Sec.~\ref{sec:intro}, global product expectation values can already be exponentially small at zero time; assuming nonzero single-site baselines, factoring out the static zero-time expectation value strips away this trivial exponential scale and isolates a dimensionless dynamical ratio starting at unity. Passing to its logarithm,
\[
 \mu_{0,i}=\Tr(O_i\rho_i),\quad \mu_0=\prod_i\mu_{0,i},\quad
 Z(s)=\mu(s)/\mu_0,\quad L(s)=\log Z(s),
\]
simultaneously fulfills both algorithmic goals introduced in Sec.~\ref{sec:intro}: additive precision in $L(s)$ translates directly into relative precision in $\mu=\mu_0 e^L$, and expanding the logarithm isolates connected dynamical contributions (Sec.~\ref{sec:methods}). We write $Z=Z(1)$ and $L=L(1)$ at the target evolution (or $\mu(t),Z(t),L(t)$ in the equal-duration specialization $t_j=t$). Throughout, $\log Z(s)$ denotes the analytic branch satisfying $L(0)=0$ on the zero-free region established below, and logarithms of positive real quantities are natural logarithms unless a base is indicated.

To move beyond bounded overlap degree, we control the convergence of this expansion around $s=0$ on dense interaction graphs using two local physical scales, namely the total interaction strength accumulated on any single site across the sequence and the worst-case local readout amplification introduced by baseline normalization. To quantify both, we combine terms sharing the same support within a segment, omit scalar-identity terms (which commute with all operators), and index each remaining nonzero term by $a=(j,S_a)$ with support $1\leq|S_a|\leq k$. Choosing positive rational norm bounds $w_a\ge\|h_a\|$ (for Pauli terms $h_a=c_aP_a$, one simply takes $w_a=|c_a|$), we set
\begin{equation}
 \Gamma=\max_i\sum_{a=(j,S_a):\,i\in S_a}|t_j|\,w_a,
 \qquad K\ge\max\{1,\max_i\|O_i/\mu_{0,i}\|\},\qquad K_*=K^k.
 \label{eq:main-certificates}
\end{equation}
Here $\Gamma$ bounds the largest cumulative interaction strength experienced by any single site across all segments, weighting couplings by strength rather than counting overlapping neighbors; in the equal-duration case $t_j=t$, it reduces to $\Gamma=|t|\kappa_{\mathrm{inc}}$ with total incident strength $\kappa_{\mathrm{inc}}=\max_i\sum_{a:i\in S_a}w_a$. For fixed $\|O_i\|$, the same absolute change in a local expectation value gives a larger relative change when $|\mu_{0,i}|$ is smaller. The parameter $K$ bounds the norm of each normalized local operator $O_i/\mu_{0,i}$. Each interaction adds at most $k$ new sites to a connected cluster, so the product of these norms over the new sites is at most $K_*=K^k$. Because $\Gamma$ depends on total incident strength rather than overlap degree, both summable power-law couplings (Appendix~\ref{app:model}) and geometry-free all-to-all models $H=\sum_i h_i+n^{-1}\sum_{i<j}J_{ij}$ with $\|h_i\|\le h$ and $\|J_{ij}\|\le1$ (satisfying $\kappa_{\mathrm{inc}}\le h+(n-1)/n$ without spatial distance or translation symmetry) maintain uniformly bounded incident strength as $n$ grows.

\subsection{Polynomial-time relative estimation}
\begin{theorem}[Informal]
\label{thm:general-main}
Consider the setting of Sec.~\ref{sec:problem-setup} with fixed interaction locality $k$, nonzero single-site baselines $\mu_{0,i}$, and an explicitly listed sequence of $d$ Hamiltonian evolutions. Under the condition
\begin{equation}
 32k^2K_*\Gamma<1,
 \label{eq:main-window}
\end{equation}
there exists a randomized classical algorithm that, for any rational $\varepsilon,\delta\in(0,1)$, estimates the global expectation value $\mu$ to relative error $\varepsilon$ with probability at least $1-\delta$. Up to a factor polynomial in the input size, its bit complexity is
\begin{equation}
 \poly(n,d,k,\log\delta^{-1})(n/\varepsilon)^{O(k+1)}.
 \label{eq:main-poly-runtime}
\end{equation}
\end{theorem}

Equation~\eqref{eq:main-window} keeps the product $K_*\Gamma$ small enough to ensure a geometrically decaying bound on higher-order connected contributions, even for all-to-all interactions. The algorithm achieves $|\widehat\mu/\mu-1|\le\varepsilon$ by estimating $L=\log(\mu/\mu_0)$ to additive error $\varepsilon/4$ and evaluating $\mu_0e^{\widehat L}$ with finite-precision arithmetic. Appendix~\ref{app:D} shows that under Eq.~\eqref{eq:main-window}, $Z(s)$ has no zeros on an open disk containing $|s|\le1$. The logarithm $L(s)$ with $L(0)=0$ is analytic on this disk, and its connected expansion converges absolutely at $s=1$. Appendix~\ref{app:model} specifies the finite-input model, and Appendix~\ref{app:algorithm} constructs the estimator and proves the bit complexity bound~\eqref{eq:main-poly-runtime}.

For equal segment durations $t_j=t$ and $\kappa_{\mathrm{inc}}>0$, Eq.~\eqref{eq:main-window} gives the explicit time window
\[
 |t|<T_{\mathrm{safe}}:=\frac{1}{32k^2\kappa_{\mathrm{inc}}K_*}.
\]

Two physical consequences of Eq.~\eqref{eq:main-window} stand out. First, the admissible regime is governed by the local normalization $K$ rather than the global baseline $\mu_0$, so at fixed $K$ an exponentially small global baseline does not shrink the short-time window. For example, local operators with $\|O_i\|=1$ and uniform single-site baseline $1/2$ yield an exponentially small global baseline $\mu_0=2^{-n}$ while maintaining $K=2$, keeping the admissible bound on $\Gamma$ (and hence $T_{\mathrm{safe}}$ at uniformly bounded $\kappa_{\mathrm{inc}}$) independent of $n$. Second, because $\Gamma$ sums duration-weighted strengths across all segments, the guarantee applies directly to finely sliced alternating drives: switching $d$ times between two noncommuting long-range Hamiltonians of per-segment incident strength at most $g$, each applied for duration $T/d$, yields $\Gamma\le gT$ while keeping $K$ unchanged in the noiseless case, so the single total-duration condition $32k^2K_*gT<1$ holds uniformly for any explicitly listed switching count $d$.

\subsection{Local channels, output sampling, and sparse inputs}
The framework extends directly to noisy dynamics with time-independent product completely positive trace-preserving (CPTP) maps $\Ecal_j=\bigotimes_i\Ecal_{j,i}$ interleaved after the Hamiltonian segments. We write the full evolution and the corresponding single-site channel at zero coherent time as
\[
 \mathcal C=\Ecal_d\circ\Ucal_d^{(t_d)}\circ\cdots\circ\Ecal_1\circ\Ucal_1^{(t_1)},
 \qquad \Bcal_i=\Ecal_{d,i}\circ\cdots\circ\Ecal_{1,i}.
\]
Theorem~\ref{thm:general-main} applies to $\mathcal C$ with $K$ computed from the zero-time local baselines $\mu_{0,i}=\Tr[O_i\Bcal_i(\rho_i)]$ and the local channels specified explicitly by their rational superoperator entries. Identity channels recover the noiseless case (Appendix~\ref{app:model}).

\begin{corollary}[Approximate output sampling]
\label{cor:sampling}
For a product input, suppose a known rational $b>0$ satisfies
$\langle z|\Bcal_i(\rho_i)|z\rangle\ge b$ for every site $i$ and each $z\in\{0,1\}$. If
\begin{equation}
 32k^2\Gamma<b^k,
 \label{eq:main-sampling-window}
\end{equation}
then for any rational $\nu\in(0,1)$ a classical algorithm samples from a distribution $\widehat p$ satisfying $\|\widehat p-p\|_{\mathrm{TV}}\le\nu$. For fixed $k$, the algorithm uses $\widetilde O(n^3/\nu^2)$ tree samples across all $n$ bits and has bit complexity polynomial in the input size, $n$, and $1/\nu$. The guarantee includes all estimator randomness and failures.
\end{corollary}

For equal segment durations $t_j=t$ and $\kappa_{\mathrm{inc}}>0$, Eq.~\eqref{eq:main-sampling-window} reduces to $|t|<b^k/(32k^2\kappa_{\mathrm{inc}})$. For example, $d$ depolarizing layers of strength $p>0$ give the uniform lower bound $b=[1-(1-p)^d]/2$. The corollary also applies to noiseless product inputs whose single-site computational-basis probabilities are uniformly bounded away from zero.

To sample an output string, we estimate each next-bit conditional log-ratio using a site-anchored tree estimator adapted from Ref.~\cite[Sec.~6.1, Lemmas~31--32]{PZC2026} (Appendix~\ref{sec:sampling-proof}). The two candidate outcomes differ only at the target site, so only clusters touching that site contribute. For per-bit accuracy $\eta$ and failure probability $\delta$, this gives a cutoff of $O(\log(1/\eta))$ and requires $O(\eta^{-2}\log(1/\delta))$ tree samples per bit.

Finally, beyond product inputs, the mean-value algorithm extends termwise to sparse superpositions of computational-basis states under nonzero local baselines, achieving relative precision whenever a rational upper bound on the cancellation ratio scaling polynomially with the input size is supplied (Corollary~\ref{cor:sparse-input} and baseline examples in Appendix~\ref{sec:F-sparse-examples}).
\section{Connected cumulants and tree importance sampling}
\label{sec:methods}

\subsection{Ordered connected cumulants and the spanning-tree bound}
To expose the algorithmic mechanism behind Theorem~\ref{thm:general-main} clearly, we first present the construction for equal segment durations $t_j=t$; Sec.~\ref{sec:methods-complexity} extends the same procedure to unequal durations $t_1,\ldots,t_d$ by a single rescaling. Expanding each segment evolution introduces local commutator maps $\Liou_a=-i[h_a,\cdot]$, which we call insertions. A two-insertion example makes the role of the logarithm transparent: writing $A(a)$ for the baseline-normalized moment with one insertion and $A(a,b)$ for two insertions applied in their physical order, the second connected cumulant is
\[
 C(a,b)=A(a,b)-A(a)A(b).
\]
When $a$ and $b$ act on disjoint supports, the product structure of $\rho_0$, $O$, and any interleaved product channels yields $A(a,b)=A(a)A(b)$, so $C(a,b)=0$ [Fig.~\ref{fig:overview}(b)]. Baseline normalization forces every untouched site to contribute unity, and taking the logarithm removes products of independent local responses.

At general order $m$, a word $\xi=(a_1,\ldots,a_m)$ is a sequence of layer-labeled insertions and $C(\xi)$ is its ordered cumulant (defined without the Taylor factor $1/m!$), retaining the physical order of all segments in the framework of Kubo~\cite{Kubo1962}. Applying the scalar moment--cumulant identity gives
\[
 L(t)=\sum_{m\ge1}\frac{t^m}{m!}\sum_{\xi\in\mathcal A^m}C(\xi),
\]
where $\mathcal A$ is the explicit list of layer-labeled terms. Because disconnected words have zero cumulant, the analytic logarithm on a zero-free disk collects only connected clusters~\cite{Ruelle1999,kotecky1986cluster,ueltschi2003cluster,fernandez2007cluster,Barvinok2016,WildAlhambra2023,SSA2025}. In the overlap graph $G(\xi)$, vertex $v$ represents insertion $a_v$, and two vertices are adjacent when the corresponding supports intersect. The central analytic bound is
\[
 |C(\xi)|\leq 2^{m-1}\tau(G(\xi))(2K_*)^m\prod_{v=1}^m w_{a_v},
\]
where $w_{a_v}\geq\|h_{a_v}\|$ is the weight of the Hamiltonian term generating the $v$th insertion, and $\tau(G(\xi))$ counts the unweighted spanning trees of $G(\xi)$. This is the factorization-based cumulant tree bound of Ref.~\cite{PZC2026}. Crucially, even though real-time evolution is noncommuting and general product operators induce normalized boundary operators that need not be positive, Appendix~\ref{app:moments} proves that ordered dynamical moments (with all local channels retained) satisfy both the local norm bound $|A(\xi|_B)|\le(2K_*)^{|B|}\prod_{v\in B}w_{a_v}$ for every subword $B\subseteq[m]$ and factorization across connected components of $G(\xi)$, which are precisely the hypotheses needed for the tree bound.

\subsection{Coupling-weighted tree importance sampling}
Even at a logarithmic cutoff $M=O(\log(n/\varepsilon))$, directly enumerating words from a list of $L_H$ terms already encounters $L_H^M$ words at order $M$ alone, yielding a quasi-polynomial count whenever $L_H$ grows polynomially with $n$. Instead, the spanning-tree factor $\tau(G(\xi))$ in the cumulant bound directly suggests how to sample connected clusters without enumerating them: generate a word together with a spanning tree that connects its insertions. For a chosen cutoff $M$, we first draw an order $m\in\{1,\ldots,M\}$ from $\pi_M(m)\propto 2^{-m}$ and a uniformly random labeled tree $T$ on $\{1,\ldots,m\}$ rooted at vertex $1$. We then draw the root term $a_1$ with probability proportional to its weight $w_{a_1}$ (total weight $W=\sum_a w_a\le n\kappa_{\mathrm{inc}}$), and walk down the tree from parent to child, drawing each child term $b$ overlapping parent $a$ with probability proportional to $w_b|S_a\cap S_b|$. This weighting is what handles dense long-range graphs: even when a parent term $a$ overlaps $O(n)$ other terms, the total weight of its candidate extensions equals $\sum_{x\in S_a}\sum_{b:\,x\in S_b}w_b\le k\kappa_{\mathrm{inc}}$, which depends only on the incident strength rather than the number of neighbors. Ordering the drawn terms by vertex label specifies a connected word $\xi$, whose ordered moment is evaluated after stably sorting insertions by segment layer.

Because a connected overlap graph $G(\xi)$ can admit multiple spanning trees, the same word $\xi$ can be generated along $\tau(G(\xi))$ different tree routes. For example, three pairwise-overlapping insertions form a triangle with $\tau=3$ spanning trees [Fig.~\ref{fig:overview}(c)]. Writing $Q_m(T,\xi)$ for the joint proposal probability conditional on $m$, we define the tree-count-corrected importance estimator
\[
 Y=\frac{t^m C(\xi)}{m!\,\pi_M(m)\,\tau(G(\xi))\,Q_m(T,\xi)}.
\]
Dividing by $Q_m(T,\xi)$ accounts for each sampling route, and dividing by $\tau(G(\xi))$ counts every word once in total across its $\tau(G(\xi))$ spanning trees, so $\mathbb E[Y]=L_{\le M}(t)$ exactly. Notably, the spanning-tree count plays a dual role: the factor $\tau(G(\xi))$ in the cumulant bound cancels identically against $1/\tau(G(\xi))$ in the estimator. Combined with $W\le n\kappa_{\mathrm{inc}}$ and the per-edge bound $k\kappa_{\mathrm{inc}}$, this cancellation leaves a uniformly bounded random variable $|Y|\leq n$ throughout $|t|<T_{\mathrm{safe}}$ (Appendix~\ref{sec:sample-complexity}).

\subsection{Polynomial complexity, unequal durations, and conditional sampling}
\label{sec:methods-complexity}
The polynomial runtime of Theorem~\ref{thm:general-main} follows from combining three ingredients. First, the cumulant tree bound yields a truncation error at most $n2^{-M}$, so $M=O(\log(n/\varepsilon))$ suffices. Second, every connected word of length $m\le M$ touches at most $kM$ active qubits (while untouched qubits factorize into unit baselines [Fig.~\ref{fig:overview}(b)]); evaluating all subset moments therefore costs $2^{O(kM)}=(n/\varepsilon)^{O(k)}$, a subset recurrence computes $C(\xi)$ in $O(3^M)$ arithmetic operations, and the matrix-tree theorem evaluates $\tau(G(\xi))$ as a reduced graph Laplacian determinant in $O(M^3)$ operations. Third, since $|Y|\le n$, Hoeffding's inequality implies that $O(n^2\varepsilon^{-2}\log(8/\delta))$ samples suffice to estimate $L$ to additive error $\varepsilon/4$ with probability at least $1-\delta$. Appendix~\ref{sec:F-bits} completes the bit-complexity analysis by incorporating exact rational arithmetic, bounded random-bit draws, and polynomial-cost exponentiation.

Two direct adaptations extend this estimator to the remaining guarantees of Sec.~\ref{sec:results}. For unequal segment durations $t_1,\ldots,t_d$ and arbitrary explicit $d$, absorbing each duration into rescaled terms $\tilde h_{j,a}=t_jh_{j,a}$ with weights $\tilde w_a=|t_j|w_a$ runs the identical construction at unit scale $s=1$, replacing $|t|\kappa_{\mathrm{inc}}$ by $\Gamma$ while $d$ enters the local channel composition and rational bit length only polynomially (Appendices~\ref{app:moments} and~\ref{app:algorithm}). For approximate output sampling (Corollary~\ref{cor:sampling}), estimating each next-bit conditional log-ratio anchors the tree root directly to interaction terms touching the next target site $j$ (dividing also by the number of insertions touching $j$ to account for root-position multiplicity); because only clusters incident on site $j$ contribute, the root weight is bounded by $\kappa_{\mathrm{inc}}$ (or $\Gamma$ at unit scale), giving an $n$-independent single-sample envelope and per-bit cutoff $O(\log(1/\eta))$ (Appendix~\ref{sec:sampling-proof}).

\section{Applications and numerical validation}
\label{sec:applications}
We now turn from general guarantees to concrete many-body dynamics. We first analyze two complementary global readouts in a two-segment inverse-square spin quench (Sec.~\ref{sec:app-readouts}), then validate the estimator numerically up to $128$ qubits against independent exact references (Sec.~\ref{sec:app-validation}), and finally clarify the relationship between finite-size low-order accuracy and asymptotic polynomial guarantees (Sec.~\ref{sec:app-asymptotic}).

\subsection{Complementary global readouts in an inverse-square quench}
\label{sec:app-readouts}
On an open chain of $n$ qubits initialized in $|0^n\rangle$, consider the two-segment noncommuting evolution $U=U_2U_1$ ($k=d=2$) generated by the inverse-square spin model
\begin{align}
 H_1&=h\sum_iX_i+J\sum_{i<j}\frac{Z_iZ_j}{(j-i)^2},\nonumber\\
 H_2&=h\sum_iZ_i+J\sum_{i<j}\frac{X_iX_j}{(j-i)^2}.
 \label{eq:main-model}
\end{align}
For $h=J=1$, the $n^2+n$ Pauli terms ($w_a=|c_a|$) have finite-chain incident strength
\[
 \kappa_n=2+2\max_i\sum_{j\ne i}|j-i|^{-2}\le10,
\]
where $\kappa_n$ sets finite-$n$ numerical time units and the upper bound $10$ provides time intervals uniform in chain length. Local single-spin flips arise in $H_1$ and long-range pair flips arise in $H_2$, so both segments enter the short-time response already at quadratic order; define $Q_n=\sum_{r=1}^{n-1}(n-r)/r^4=\Theta(n)$.

From the same computational-basis measurement on $U(t)|0^n\rangle$, two complementary global readouts probe distinct aspects of this quench [Fig.~\ref{fig:overview}(a)]. The first is the global return probability for a pure product input $|\psi_0\rangle=\bigotimes_i|\psi_i\rangle$ and product projector $O=|\psi_0\rangle\langle\psi_0|$,
\begin{equation}
 P_{\mathrm{return}}(t)=|\langle\psi_0|U(t)|\psi_0\rangle|^2,
 \label{eq:return-main}
\end{equation}
whose intensive rate $-n^{-1}\log P_{\mathrm{return}}$ quantifies the accumulated disturbance per site and serves as a standard diagnostic of post-quench return dynamics~\cite{CamposVenuti2010,Heyl2013,Heyl2018,Piroli2018}. Since $\mu_0=1$ and $K=1$, Theorem~\ref{thm:general-main} guarantees relative estimation for $|t|<1/(32k^2\kappa_{\mathrm{inc}})$: an additive log error $\varepsilon$ gives relative error at most $e^\varepsilon-1$ and intensive rate error $\varepsilon/n$, extending polynomial short-time return estimation beyond the bounded-overlap setting of Ref.~\cite{WildAlhambra2023}. For Eq.~\eqref{eq:main-model} with $h=J=1$, the uniform interval is $|t|<1/1280$ and
\begin{equation}
 \log P_{\mathrm{return}}=-(n+Q_n)t^2+O(nt^4),
 \label{eq:return-response}
\end{equation}
showing extensive contributions from both onsite fields and long-range pair couplings. Crucially, because $H_1$ and $H_2$ are real symmetric, transposing the scalar amplitude $\langle0^n|U_2U_1|0^n\rangle$ shows that $P_{\mathrm{return}}(t)$ is strictly invariant under reversing the two evolution segments ($U_2U_1\leftrightarrow U_1U_2$) at every chain length $n$.

The second readout tracks fluctuations in the excitation number $N_{\mathrm{exc}}$, the number of ones in the measured bit string. For rational $0<r<1$, the local operator $O_i(r)=r|0\rangle\langle0|+|1\rangle\langle1|$ defines
\begin{equation}
 F_r(t)=\mathbb E[r^{n-N_{\mathrm{exc}}}],
 \label{eq:count-main}
\end{equation}
with $\|O_i(r)\|=1$ and local baselines in $[r,1]$ for every product input, so $K=r^{-1}$ and Theorem~\ref{thm:general-main} applies for $|t|<r^k/(32k^2\kappa_{\mathrm{inc}})$. Writing $s=-\log r>0$ links $F_r(t)$ to the moment-generating function studied in trapped-ion experiments and numerical cumulant analyses~\cite{JoshiFCS2025,ValliFCS2025},
\[
 G(s,t)=\mathbb E e^{sN_{\mathrm{exc}}}=r^{-n}F_r(t),\qquad
 \log G=-n\log r+\log\mu_0+L(t),
\]
which weights higher excitation counts more strongly (with $\mu_0=r^n$ and $\log G=L$ for input $|0^n\rangle$) and turns a log estimate into a controlled Chernoff tail bound $\Pr(N_{\mathrm{exc}}\ge a)\le\exp(\widehat{\log G}+\varepsilon-sa)$ on the estimator's success event. Setting $r=1/2$ concretely illustrates the exponentially small baseline regime of Sec.~\ref{sec:results}: $\mu_0=2^{-n}$ while $K=2$, yielding the uniform interval $|t|<1/5120$ for Eq.~\eqref{eq:main-model} and
\begin{equation}
 \log(F_{1/2}/2^{-n})=(n+3Q_n)t^2+O(nt^4),
 \label{eq:main-response}
\end{equation}
where the factor of three on $Q_n$ reflects the larger weight of pair excitations. In contrast to the reversal invariance of $P_{\mathrm{return}}$, at $n=3$ the $t^4$ coefficient of this logarithm equals $1461/512$ for $U_2U_1$ versus $-29259/512$ for $U_1U_2$, a difference of $60$, demonstrating that the counting readout resolves the noncommuting segment order at fourth order (Appendix~\ref{sec:application-details}). Finally, as an explicit illustration of Corollary~\ref{cor:sampling} in Eq.~\eqref{eq:main-model}, adding local depolarization of strength $p=1/4$ after each segment gives zero-time local outcome probabilities bounded below by $b=7/32$, so approximate output sampling holds uniformly in $n$ for $|t|<49/1310720$, including $|t|\le1/30000$ (Appendix~\ref{sec:F-model}).

\subsection{Exact-reference numerical validation up to 128 qubits}
\label{sec:app-validation}
\begin{figure}[t]
\centering\includegraphics[width=.96\linewidth]{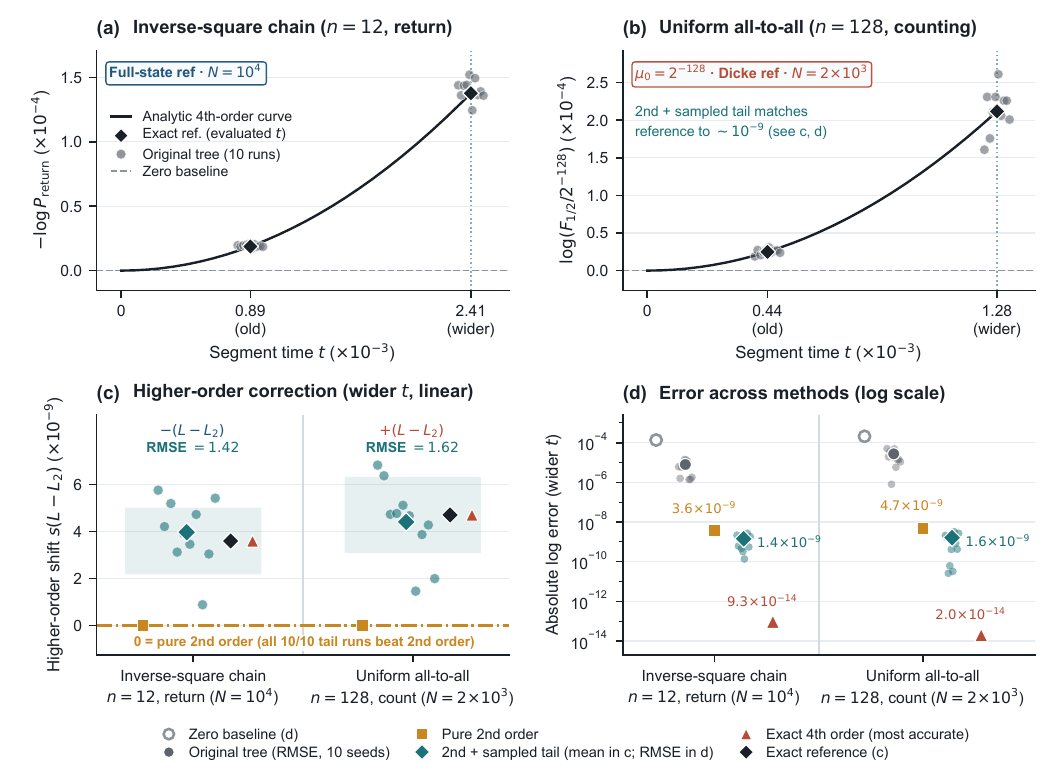}
\caption{Short-time normalized logarithmic response and higher-order resolution in two representative long-range models. (a) Twelve-qubit inverse-square spin chain, global return probability (10,000 tree samples per run; independent full-state rational reference). (b) 128-qubit uniform all-to-all spin model, $r=1/2$ excitation-number counting readout with baseline $\mu_0=2^{-128}$ (2,000 samples per run using the explicit interaction list; independent exact reference computed in the permutation-symmetric Dicke subspace). In (a,b), the solid black line shows the analytic fourth-order curve for visual guidance, black diamonds mark the independent exact reference solely at the two evaluated segment times (the conservative and wider guaranteed time points, with sampled words reused between times within each seed), gray dots show all ten independent runs of the original tree estimator, and the gray dashed line marks the zero baseline; estimates from analytic second order plus sampled higher-order tail coincide with the reference at the $10^{-4}$ scale (errors $\sim10^{-9}$). (c) Linear zoom of the higher-order correction beyond analytic second order $L_2=c_2t^2$ at the wider guaranteed time, plotted as $-(L-L_2)$ for return and $+(L-L_2)$ for counting. Zero (ochre dash-dotted line and square) corresponds to pure second order. Pale teal dots show all ten independent runs of second order plus sampled tail, the bold teal diamond marks their empirical mean, and the shaded band indicates $\mathrm{ref}\pm\mathrm{RMSE}$ ($1.42\times10^{-9}$ for the 12-qubit chain and $1.62\times10^{-9}$ for the 128-qubit all-to-all model); all 10/10 runs beat pure second order ($3.59\times10^{-9}$ and $4.70\times10^{-9}$), while exact fourth order (terracotta triangle) sits directly on the exact reference (black diamond). (d) Absolute logarithmic error across methods at the wider guaranteed time on a logarithmic scale: zero baseline (open gray circle), original tree estimator (ten runs and RMSE, charcoal circle), pure second order (ochre square), second order plus sampled tail (ten runs and RMSE, teal diamond), and exact fourth order (terracotta triangle). Adding exact second order reduces the tree-sampling RMSE by $5.6\times10^3$ (12-qubit chain) and $1.7\times10^4$ (128-qubit all-to-all), while deterministic fourth order achieves the highest accuracy in both instances ($9.3\times10^{-14}$ and $2.0\times10^{-14}$).}
\label{fig:validation}
\end{figure}

Because the leading quadratic responses~\eqref{eq:return-response} and~\eqref{eq:main-response} are easily obtained analytically while subtler dynamical structure appears at higher orders, a stringent numerical test must check whether the estimator resolves genuine corrections beyond second order and maintains relative accuracy at large system sizes. To achieve both without sacrificing independent exact references, we pair two complementary benchmarks: (i) the inverse-square chain~\eqref{eq:main-model} up to $n=12$ qubits, verified against independent full-Hilbert-space rational references, and (ii) a geometry-free uniform all-to-all spin model obtained by replacing $J/(j-i)^2$ in Eq.~\eqref{eq:main-model} with uniform pair couplings $J/(n-1)$ ($h=J=1$, normalized so that the incident strength is exactly $\kappa_{\mathrm{inc}}=4$ for every $n\ge2$), tested up to $n=128$ qubits. In the all-to-all model, permutation symmetry supplies an independent exact reference in the $(n+1)$-dimensional Dicke subspace (with rigorous total reference error below $1.5\times10^{-20}$ at every evaluated point), whereas our tree sampler runs directly on the explicit interaction list without exploiting symmetry. Across ten configurations ($n=8,12$ chains with ten runs of 10,000 samples; $n=32,64,128$ all-to-all models with ten runs of 2,000 samples; $1.04\times10^6$ samples in total across both stochastic estimators), we compare four methods using exact rational local moments, subset cumulants, tree counts, and weights: the original tree estimator ($m=1,\ldots,M$), pure analytic second order $L_2=c_2t^2$, exact second order plus tree sampling of the higher-order tail (even $m$ with $4\le m\le M$, since odd log coefficients vanish by symmetry), and exact deterministic fourth order $L_4=c_2t^2+c_4t^4$. For each configuration, we evaluate all four methods at two times, one within the conservative window $|t|<T_{\mathrm{safe}}$ of Theorem~\ref{thm:general-main} and one beyond it. Both times satisfy $8ek\kappa_{\mathrm{inc}}K_*|t|<1$, which suffices for analyticity and the bounds on the truncation error and sample magnitude in Appendices~\ref{app:D} and~\ref{app:algorithm}. We choose the cutoffs before sampling to keep the truncation tails below $2.5\times10^{-13}$ and reuse the sampled words at both times within each seed (Appendix~\ref{sec:pilot-benchmarks}).

Figure~\ref{fig:validation} compares the two representative systems, highlighting the higher-order corrections at the longer evolution time in each case. On the 12-qubit inverse-square chain return probability ($t=9/3740\simeq2.41\times10^{-3}$), the normalized response is $-\log P_{\mathrm{return}}=1.38\times10^{-4}$ [Fig.~\ref{fig:validation}(a)]. Pure second order leaves a higher-order discrepancy of $3.59\times10^{-9}$, whereas adding tree sampling of the higher-order tail lowers the ten-seed RMSE to $1.42\times10^{-9}$ ($2.53\times$ below pure second order with all $10/10$ runs winning, and $5.6\times10^3\times$ below the original tree RMSE of $8.02\times10^{-6}$) [Fig.~\ref{fig:validation}(c,d)]. On the 128-qubit uniform all-to-all counting readout ($t=9/7040\simeq1.28\times10^{-3}$), the zero-time baseline is exponentially small ($\mu_0=2^{-128}$) while short-time evolution produces a normalized logarithmic shift of $2.12\times10^{-4}$ [Fig.~\ref{fig:validation}(b)]. Pure second order leaves an error of $4.70\times10^{-9}$, whereas sampling the higher-order tail achieves RMSE $1.62\times10^{-9}$ ($2.91\times$ below pure second order with all $10/10$ runs winning, and $1.7\times10^4\times$ below the original tree RMSE of $2.76\times10^{-5}$) [Fig.~\ref{fig:validation}(c,d)]. Across all ten configurations (Appendix~\ref{sec:pilot-benchmarks} and Fig.~\ref{fig:pilot-overview}), evaluating second order analytically and restricting tree sampling to the higher-order tail reduces RMSE by $1.66\text{--}3.06\times$ relative to pure second order and by $2.7\times10^3\text{--}7.2\times10^4\times$ relative to original tree sampling at equal sample counts.

To verify the complete finite-precision bit-complexity pipeline of Theorem~\ref{thm:general-main} as well (including 24-bit grid rounding and rational exponential reconstruction), a complementary 800,000-sample suite evaluates Eq.~\eqref{eq:main-model} across $n=2,4,6,8$ for both readouts at $0.1,0.5,0.9\,T_{\mathrm{safe}}$ with an additive log tolerance of $10^{-6}$ (ten runs of $10^4$ samples per configuration; Appendix~\ref{sec:numerical-details} and Fig.~\ref{fig:baseline}). At $n=8$ and $t=0.9\,T_{\mathrm{safe}}$, the original tree estimator reaches log RMSE $1.09\times10^{-6}$ for return ($6/10$ runs below $10^{-6}$) and $9.32\times10^{-8}$ for counting ($10/10$ below $10^{-6}$), compared with zero-order baseline errors $1.33\times10^{-5}$ and $1.64\times10^{-6}$, respectively. For this log tolerance and $\delta=0.05$, Eq.~\eqref{eq:E-tree-N} gives a sufficient Hoeffding budget of $1.8432\times10^{16}$ samples. Figure~\ref{fig:baseline} isolates the negligible finite-precision rounding differences.

\subsection{Practical low-order accuracy versus asymptotic guarantees}
\label{sec:app-asymptotic}
As Fig.~\ref{fig:validation}(d) makes explicit, deterministic fourth order attains the lowest error in every tested finite instance ($9.31\times10^{-14}$ for 12-qubit chain return and $1.96\times10^{-14}$ for 128-qubit all-to-all counting) and also outperforms stochastic sampling in an independent one-second end-to-end wall-clock comparison on $n=8,12$ chains (Appendix~\ref{sec:pilot-benchmarks}). Fixed-order truncations, however, cannot guarantee a uniform tolerance across system sizes and precision targets. Even for the independent-spin return signal,
\begin{equation}
 L(t)=n\log\cos^2t=-nt^2-\frac n6t^4+O(nt^6),
 \label{eq:fixed-order-example}
\end{equation}
the error of any fixed-order truncation grows linearly with $n$ at fixed sufficiently small nonzero $t$. Achieving a prescribed tolerance $\varepsilon$ uniformly in $n$ therefore requires growing the truncation order with system size. Given $n$ and $\varepsilon$, our tail bound allows pre-selecting $M=O(\log(n/\varepsilon))$; at that growing cutoff, tree importance sampling maintains polynomial bit complexity, whereas direct enumeration of the full word sum carries the quasi-polynomial upper bound analyzed in Appendix~\ref{app:related}. The independent-spin precision-scaling map in Appendix~\ref{sec:independent-spin} illustrates how the accumulated response and precision requirements scale with $n$ and $t$.

\FloatBarrier
\section{Discussion}
\label{sec:discussion}
Conceptually, our results show that short-time classical tractability of global product observables does not require a sparse interaction graph or spatial geometry. Instead, for fixed interaction locality $k$ and an explicitly listed segment sequence, sufficiently small cumulative per-site interaction strength $\Gamma$ relative to the local normalization $K$ suffices for polynomial-time relative estimation across noncommuting multi-segment dynamics and interleaved product channels. The algorithm also supports approximate output sampling when zero-time single-site outcome probabilities obey a uniform positive lower bound. At the same time, this guarantee does not extend to arbitrary many-body states or long-time evolution beyond the small-$\Gamma$ regime.

From an algorithmic standpoint, the direct cumulant-tree proof tightly links analytic control and computation: the same spanning-tree structure establishes convergence, bounds the single-sample magnitude, and allows the truncation order to grow logarithmically with system size and inverse precision. Our numerical benchmarks on inverse-square chains and 128-qubit all-to-all models confirm both the construction and a practical route to variance reduction, showing that evaluating the analytic second-order contribution explicitly and restricting tree sampling to the higher-order tail lowers empirical RMSE by three to four orders of magnitude while quantifying the accuracy of deterministic low-order approximations; combining exact higher-order terms, such as fourth order, with tail sampling offers a natural direction for further variance reduction. Narrowing the remaining gap between worst-case Hoeffding sample budgets and observed empirical accuracy motivates sharper, observable-tailored variance bounds, while specialized local-moment evaluation could reduce the cost per sample and observable-dependent convergence analyses may widen the certified short-time interval.

More broadly, our estimator complements several established cluster and diagrammatic approaches in quantum many-body physics. Numerical linked-cluster expansions deterministically sum connected lattice contributions for equilibrium and quench dynamics~\cite{Rigol2006,Rigol2014,Richter2020}, while diagrammatic Monte Carlo stochastically samples connected perturbative graphs in the thermodynamic limit~\cite{VanHoucke2010,Rossi2017}, and hybrid schemes combine cluster corrections with tensor-network or operator-basis representations~\cite{Molnar2015,vonKeyserlingk2022,MidhaZhang2026}. By providing an explicit polynomial-time relative-error guarantee under dense summable or geometry-free couplings and local product noise, the present framework helps delineate the short-time and noisy regimes accessible to provable classical simulation when benchmarking programmable quantum simulators~\cite{Daley2022,Youngseok2023evidence}.

Several natural theoretical frontiers remain open. Extending analytic continuation across larger zero-free regions (for instance through Pad\'e or cluster-expansion resummations) could reach longer evolution times, and stabilizing derivatives of the estimated generating function could enable rigorous extraction of higher-order counting cumulants or full excitation distributions. Equally interesting is the extension to continuous Lindblad dynamics and general continuous time-dependent Hamiltonians $H(s)$. Moving from explicitly listed piecewise-constant segments to continuous $H(s)$ introduces a substantive algorithmic obstacle beyond a small integrated-strength condition: coarse time queries can miss narrow pulses, and standard operator-norm additive discretization bounds do not directly control logarithmic accuracy for exponentially small global signals, so a polynomial guarantee will require specifying a computable time representation together with relative-error discretization bounds.

\section*{Data availability}
The code, fixed random seeds, numerical datasets, exact verification scripts and figure-generation scripts that support the findings of this article are available from the corresponding author upon reasonable request.

\section*{Competing interests}
The authors declare no competing interests.

\section*{AI Use Disclosure}
We used OpenAI Codex (GPT-6 series) to help develop and check the proofs, compare our results with prior work, implement the estimators, run and analyze the numerical experiments, design the schematic, write TikZ and Matplotlib code, and draft and revise the manuscript. We directed checks of the sampling identities by exact enumeration on small systems and compared the estimates with independent calculations in the full Hilbert space and the permutation-symmetric subspace. We take full responsibility for the results and the content of the manuscript.

\section*{Acknowledgments}
\noindent This work was supported by the National Natural Science Foundation of China (Grant Nos.~62501060, 62461160263, 12361161602, and 62131002), the Quantum Science and Technology-National Science and Technology Major Project (Grant No.~2023ZD0300200), NSAF (Grant No.~U2330201), the Beijing Natural Science Foundation (Grant No.~Z250004), and the Beijing Science and Technology Planning Project (Grant No.~Z25110100810000). We thank the High-performance Computing Platform of Peking University for providing computational resources.
\bibliography{ref}

\clearpage
\widetext
\appendix

\section{Finite inputs and interaction bounds}
\label{app:model}

The appendices prove the main theorem and its local-channel extension together. We use an explicitly listed sequence of $d$ segment evolutions and product CPTP maps, with identity maps giving the noiseless theorem. The quantitative interaction requirement is Eq.~\eqref{eq:main-window}, which asks that the explicitly computable cumulative incident strength $\Gamma$ be sufficiently small relative to $k$ and $K$ (reducing to $|t|<T_{\mathrm{safe}}$ in terms of $\kappa_{\mathrm{inc}}$ in the equal-duration case). The following geometric class supplies one useful sufficient condition for the per-segment incident strength to stay uniformly bounded as the system grows.

\subsection{Summable long-range interactions}

We specify this class on a finite lattice $\Lambda\subset\mathbb{Z}^D$ with $n:=|\Lambda|$ sites through a bound on the total interaction strength associated with each pair of sites, using the Manhattan distance $\operatorname{dist}(x,y)=\|x-y\|_1$.

\begin{definition}[Long-range $k$-local interaction system]
\label{def:S-wlr}
Fix integers $D\ge 1$ and $k\ge 1$, a decay exponent $\alpha>D$, and strength parameters $J,J_0>0$. We say that the layer Hamiltonians $\{H_j\}_{j=1}^{d}$ belong to the long-range interaction class if the following hold for every $j\in\{1,\dots,d\}$.
\begin{enumerate}[label=(\alph*),leftmargin=2.2em]
\item If $h_{j,X}\neq 0$, then $1\le |X|\le k$.
\item Onsite terms satisfy $\|h_{j,\{x\}}\|\leq J_0$ for all sites $x$.
\item For every pair of distinct sites $x,y\in\Lambda$,
\begin{equation}
\sum_{X\ni x,y}\|h_{j,X}\|\le \frac{J}{(1+\operatorname{dist}(x,y))^{\alpha}}.
\label{eq:S-pairwise-decay}
\end{equation}
\end{enumerate}
\end{definition}

From the above definition, the quantity
\begin{equation}
\Xi_{\alpha,D}:=\sup_{x\in\Zlat^D}\sum_{y\in\Zlat^D\setminus\{x\}}\frac{1}{(1+\operatorname{dist}(x,y))^{\alpha}}
\label{eq:S-Xi}
\end{equation}
is finite since $\alpha>D$. To translate this summability into an incident-strength bound, fix a layer index $j$ and qubit $x$:
\begin{align}
\sum_{X\ni x}\|h_{j,X}\|
&\le \|h_{j,\{x\}}\|+\sum_{y\in\Lambda\setminus\{x\}}\sum_{X\ni x,y}\|h_{j,X}\| \nonumber\\
&\le \|h_{j,\{x\}}\|+J\sum_{y\in\Lambda\setminus\{x\}}\frac{1}{(1+\operatorname{dist}(x,y))^{\alpha}}
\le \|h_{j,\{x\}}\|+J\Xi_{\alpha,D},
\label{eq:S-kappa-bound}
\end{align}
so the incident interaction strength is bounded uniformly in system size. Geometry is not required: a disordered all-to-all Hamiltonian $H=\sum_i h_i+n^{-1}\sum_{i<j}J_{ij}$ with $\|h_i\|\le h$ and $\|J_{ij}\|\le1$ has no spatial distance or translation symmetry, yet still satisfies $\kappa_{\mathrm{inc}}\le h+(n-1)/n<h+1$ uniformly in $n$.

\subsection{Normalized expectation values and channels}

As above, $\Lambda$ is finite with $n=|\Lambda|$, and the segment sequence of length $d$ is explicitly listed as part of the input (so $d$ may grow with $n$, while $k$ is fixed). The product operator (in particular, a Hermitian product observable) and input state considered in this work are
\[
O=O_1\otimes O_2\otimes\cdots\otimes O_n,
\qquad
\rho=\rho_{1}\otimes \rho_{2}\otimes\cdots\otimes \rho_{n},
\]
respectively. Here we assume that $\|O_i\|\le 1$ for all $i$, and that each $\rho_i$ is a single-qubit quantum state. This class includes global Pauli strings, parity operators, and products of local observables used to probe many-body correlations, under the nonzero-baseline condition stated below.

For each segment let $\Ecal_j=\bigotimes_{i=1}^n\Ecal_{j,i}$ be a time-independent product CPTP map. We write $\Bcal=\Ecal_d\circ\cdots\circ\Ecal_1=\bigotimes_i\Bcal_i$ for the composition of the local channels at zero coherent time. All local superoperator entries are rational input data. The identity choice gives noiseless dynamics. A useful specialization is the same depolarizing map after every segment,
\[
 \Ecal_i(A)=(1-p)A+p\Tr(A)I/2,\qquad 0\le p\le1.
\]
Its linear action on arbitrary operators is needed for commutator moments and sparse-input outer products (dyads).

The coherent layers are generated by Hamiltonian evolutions with rational durations $t_1,\ldots,t_d\in\mathbb{Q}$,
\begin{equation}
\Ucal_j^{(t_j)}(\cdot)=e^{-iH_j t_j}(\cdot)\, e^{iH_j t_j},
\label{eq:S-coherent}
\end{equation}
where each Hamiltonian
\begin{equation}
H_j=\sum_{X\subseteq\Lambda} h_{j,X}
\end{equation}
has locality at most $k$ and explicit positive rational term bounds $w_{j,X}\ge\|h_{j,X}\|$. Definition~\ref{def:S-wlr} is one sufficient long-range condition. Introducing a single complex scaling parameter $s$, the target quantum mean value is the value at $s=1$ of
\begin{equation}
\mu(s)=\Tr\!\Bigl[O\bigl(\Ecal_d{\circ}\Ucal_d^{(st_d)}{\circ}\cdots{\circ}\Ecal_1{\circ}\Ucal_1^{(st_1)}\bigr)(\rho)\Bigr],
\label{eq:S-mu}
\end{equation}
which reduces to $\mu(t)$ when $t_j=t$ for all $j$ (replacing $s$ by $t$ and omitting the $t_j$ factors). To construct a classical algorithm for estimating $\mu=\mu(1)$, we first normalize it by $\mu_0:=\mu(0)=\Tr\!\bigl[O\,\Bcal(\rho)\bigr]$. Assuming $\mu_0\neq 0$, we define the normalized expectation value $Z(s):=\mu(s)/\mu_0$ and consider the logarithm
\begin{equation}
L(s)=\log Z(s).
\end{equation}
Since $\mu_0=\prod_i\mu_{0,i}$ with $\mu_{0,i}=\Tr[O_i\Bcal_i(\rho_i)]$, the normalization requires every $\mu_{0,i}$ to be nonzero. For repeated depolarization, $\rho=|0^n\rangle\langle0^n|$ and $O=Z^{\otimes n}$, for example, $\mu_0=(1-p)^{dn}$. The logarithm always denotes the analytic branch with $L(0)=0$.

In the following sections, it is convenient to express the same quantity in Liouville space. Let $\Liou_j=-i[H_j,\cdot]$ be the coherent generator, and let $\mathsf{L}_j$ denote its matrix representation under vectorization. Then we may rewrite the normalized mean value as
\begin{equation}
Z(s)=\mu(s)\mu_0^{-1}=\langle\!\langle Q^\dagger|\Ecal_d e^{st_d\mathsf{L}_d}\cdots \Ecal_1 e^{st_1\mathsf{L}_1}|\rho\rangle\!\rangle,
\label{eq:S-liouville}
\end{equation}
where $Q=\bigotimes_{i=1}^n Q_i$ with $Q_i=\mu_{0,i}^{-1}O_i$. Finally, we define
\begin{equation}
K_{\mathcal E}:=\max_{1\le i\le n}\|Q_i\|
=\max_{1\le i\le n}\frac{\|O_i\|}{\bigl|\Tr\!\bigl(O_i\Bcal_i(\rho_i)\bigr)\bigr|}
\label{eq:S-Kdp}
\end{equation}
as a parameter that measures the effect of the normalization. Throughout, Liouville inner products follow the Hilbert--Schmidt convention $\langle\!\langle A|B\rangle\!\rangle=\Tr(A^\dagger B)$, so $\langle\!\langle Q^\dagger|A\rangle\!\rangle=\Tr(QA)$ even when $O$ is non-Hermitian or $\mu_{0,i}$ is complex.

\paragraph*{Finite input and computable bounds.}
The segment sequence and term lists are supplied explicitly, each nonzero term acts on at most $k$ qubits, and all matrix entries, local channel entries, segment durations $t_1,\ldots,t_d$, and requested tolerances are rational (complex entries have rational real and imaginary parts). Hermiticity, state positivity and normalization, and $\|O_i\|\leq1$ are input promises. Let $B_{\mathrm{in}}$ include the explicit segment and term lists, site labels, durations, and all input and bound bit lengths (so $d\le B_{\mathrm{in}}$). Choose positive rational weights $w_a\geq\|h_a\|$ and rational $K\geq\max\{1,K_{\mathcal E}\}$. Computable rational choices are available: for a term on $s\leq k$ qubits one may use $w_a=2^s\max_{u,v}(|\Re(h_a)_{uv}|+|\Im(h_a)_{uv}|)$, which is at most $2^{k+1}\|h_a\|$, and the analogous two-dimensional bound for $Q_i$. Zero and scalar-identity terms are omitted, so every listed term satisfies $1\leq|S_a|\leq k$; terms with the same layer and support can first be merged. Pauli terms admit the exact weight $|c_a|$.
\begin{equation}
 \Gamma:=\max_i\sum_{a=(j,S_a):\,i\in S_a}|t_j|\,w_a,\qquad
 \kappa_{\mathrm{inc}}:=\max_i\sum_{a:i\in S_a}w_a,\qquad K_*:=K^k.
 \label{eq:S-input-mass}
\end{equation}
If $\Gamma=0$, the algorithm returns $L=0$ and $\mu=\mu_0$ exactly. When $\kappa_{\mathrm{inc}}=0$, we take all equal-duration time thresholds to be $+\infty$.
In the equal-duration case $t_j=t$, $\Gamma=|t|\kappa_{\mathrm{inc}}$, and with the stated weight construction $\kappa_{\mathrm{inc}}\leq2^{k+1}d(J_0+J\Xi_{\alpha,D})$. For an alternating drive of $d$ segments with durations $t_j=T/d$ and per-segment incident strength at most $g$, one instead has $\Gamma\le gT$ uniformly in $d$. The normalization factor $K$ quantifies how local overlaps determine the admissible evolution strength: smaller local baselines $\mu_{0,i}$ enlarge $K$ and narrow the bound $32k^2K_*\Gamma<1$. The proofs also allow a product operator $R=\bigotimes_iR_i$ with $\|R_i\|_1\leq1$, provided the same baseline conditions hold.

\section{Ordered dynamical moments}
\label{app:moments}
To treat unequal rational durations $t_1,\ldots,t_d$ in the same notation as the equal-duration case, absorb each duration into the rescaled Hermitian terms $\tilde h_a:=t_jh_a$ with positive rational weights $\tilde w_a:=|t_j|w_a\ge\|\tilde h_a\|$ for layers with $t_j\ne0$, omitting terms with $t_j=0$ from the active term list $\mathcal A$ while retaining every channel $\Ecal_j$ in $\Bcal$ and in every restricted moment below. Then Eq.~\eqref{eq:S-liouville} takes the equal-parameter form $\langle\!\langle Q^\dagger|\Ecal_d e^{s\tilde{\mathsf L}_d}\cdots\Ecal_1 e^{s\tilde{\mathsf L}_1}|\rho\rangle\!\rangle$ with total incident strength $\max_i\sum_{a:i\in S_a}\tilde w_a=\Gamma$, evaluated at $s=1$. Accordingly, in Appendices~\ref{app:moments}--\ref{app:algorithm} we write the expansion in a single scalar variable $t$ with terms $h_a$, weights $w_a$, and incident strength $\kappa_{\mathrm{inc}}$; substituting $(t,h_a,w_a,\kappa_{\mathrm{inc}})\mapsto(1,\tilde h_a,\tilde w_a,\Gamma)$ yields the general unequal-duration result directly, with $|t|<T_{\mathrm{safe}}$ corresponding exactly to $32k^2K_*\Gamma<1$.

Write $\mathcal A$ for the list of layer-labeled terms $a=(j,S_a)$ and $\Liou_a=-i[h_a,\cdot]$. A word $\xi=(a_1,\ldots,a_m)$ has distinct occurrence positions even when term labels repeat. Sorting positions by layer while preserving their order within a layer gives lists $(a_{j,1},\ldots,a_{j,m_j})$. Define
\begin{equation}
 A(\xi)=\mu_0^{-1}\Tr\!\left[O\,
 \Ecal_d\Liou_{a_{d,m_d}}\cdots\Liou_{a_{d,1}}
 \cdots\Ecal_1\Liou_{a_{1,m_1}}\cdots\Liou_{a_{1,1}}(\rho)\right].
 \label{eq:ordered-moment}
\end{equation}
The rightmost operation acts first. Every channel remains present when its layer has no insertion. The empty word gives $A(\varnothing)=1$. Restriction $\xi|_B$ to positions $B\subseteq[m]:=\{1,\ldots,m\}$ preserves their inherited order. Its overlap graph $G(\xi)$ has one vertex per occurrence and an edge exactly when two supports intersect. Thus this graph describes insertions, while the physical coupling graph describes sites.

For example, let $a,b$ belong to the first layer and $c$ to the second. The three words $(a,b,c)$, $(a,c,b)$ and $(c,a,b)$ all give
\[
 A(c,a,b)=\mu_0^{-1}\Tr[O\,\Ecal_2\Liou_c
 \Ecal_1\Liou_b\Liou_a(\rho)].
\]
They preserve the order of $a,b$ within the first layer, and their combined Taylor weight is $3/3!=1/(2!1!)$. Restricting to the occurrence of $c$ gives $A(c)=\mu_0^{-1}\Tr[O\,\Ecal_2\Liou_c\Ecal_1(\rho)]$, retaining the first channel. This example illustrates how stable layer sorting, interleaving multiplicity and word restriction enter the expansion.

The cumulant of $\xi$ is defined without the Taylor factor $1/m!$:
\begin{equation}
 C(\xi)=\sum_{\pi\in\Pi([m])}(-1)^{|\pi|-1}(|\pi|-1)!\prod_{B\in\pi}A(\xi|_B),
 \label{eq:cumulant}
\end{equation}
where $\Pi([m])$ denotes the set of partitions of $[m]$.
\begin{lemma}[Moment and cumulant expansions]
\label{lem:full-word}
As formal power series,
\begin{align}
 Z(t)&=1+\sum_{m\ge1}\frac{t^m}{m!}\sum_{\xi\in\mathcal A^m}A(\xi),\\
 \log Z(t)&=\sum_{m\ge1}\frac{t^m}{m!}\sum_{\xi\in\mathcal A^m}C(\xi).
 \label{eq:F-fullsum}
\end{align}
\end{lemma}
\begin{proof}
Expand each segment exponential with denominator $m_j!$. A fixed ordered configuration in the layers has $m!/\prod_jm_j!$ interleavings among layers. Repeated term labels do not change this count: an interleaving specifies the sequence of layer labels, while the order within each layer is fixed. Dividing the unrestricted word sum by $m!$ therefore recovers the layerwise Taylor coefficients.

For a fixed partition $\pi$ of $[m]$, term assignments to its blocks are independent, and stable sorting commutes with taking a subsequence. Hence
\[
 \sum_{\xi\in\mathcal A^m}\prod_{B\in\pi}A(\xi|_B)
 =\prod_{B\in\pi}\left(\sum_{\eta\in\mathcal A^{|B|}}A(\eta)\right).
\]
The scalar moment--cumulant identity for exponential generating functions proves the second identity. It identifies the coefficient after the full word sum, preserving the physical order of all overlapping operations.
\end{proof}

\begin{lemma}[Local bound and factorization]
\label{lem:moment}
For $b=|B|$, the ordered moments obey
\begin{equation}
 |A(\xi|_B)|\le(2K_*)^b\prod_{v\in B}w_{a_v}.
 \label{eq:D-moment-bound}
\end{equation}
Every restricted moment factors over the connected components of the induced overlap graph $G(\xi)[B]$. Disconnected words have $C(\xi)=0$.
\end{lemma}
\begin{proof}
Only the union $U$ of inserted supports is active, with $|U|\le kb$. An inactive site contributes $\Tr[Q_i\Bcal_i(\rho_i)]=1$. On $U$, the normalized operator has norm at most $K^{|U|}$ and the input has trace norm one. Each commutator satisfies $\|[h_a,A]\|_1\le2w_a\|A\|_1$. Each CPTP channel contracts trace norm on arbitrary intermediate matrices: its adjoint is unital completely positive and contracts operator norm, so Schatten duality gives the trace-norm bound. This proves Eq.~\eqref{eq:D-moment-bound}.

Different connected components have disjoint spatial supports. Within each layer, their operations act on separate tensor factors, and the product channels preserve this separation across layers. The normalized traces therefore multiply, with the internal order of every component unchanged. To see cumulant cancellation, introduce commuting variables $z_v$ with $z_v^2=0$ and form $\sum_{B\subseteq[m]}A(\xi|_B)\prod_{v\in B}z_v$. Factorization splits this polynomial over graph components. Its formal logarithm is a sum over separate components, so its full multilinear coefficient, equal to $C(\xi)$, vanishes for a disconnected graph. The same proof applies to a product operator input with local trace norms at most one and the stated nonzero normalizations.
\end{proof}

\section{Cumulant tree bound and analyticity}
\label{app:D}
The following lemma formulates the factorization argument of Putterman, Zlokapa and Cotler~\cite[Sec.~6.1, Fact~6.1]{PZC2026} for general bounded moments, building on dependency-graph cumulant and tree-bound methods~\cite{fernandez2007cluster,FerayMeliotNikeghbali2016}. Their statement concerns ordered Pauli moments; the proof below uses the same combinatorial argument and verifies its hypotheses for the dynamical moments. Let $\tau(G)$ be the number of unweighted spanning trees, with $\tau=1$ for one vertex and $\tau=0$ for a disconnected graph.

\begin{lemma}[Cumulant tree bound]
\label{lem:E-tree}
Let $M(\varnothing)=1$, $|M(B)|\leq1$, and suppose $M(B)$ factors over the connected components of every induced graph $G[B]$. Then
\begin{equation}
 \left|\sum_{\pi\in\Pi([m])}(-1)^{|\pi|-1}(|\pi|-1)!\prod_{B\in\pi}M(B)\right|
 \leq2^{m-1}\tau(G).\label{eq:E-abstract-tree}
\end{equation}
In particular, the ordered dynamical moments satisfy
\begin{equation}
 |C(\xi)|\leq2^{m-1}\tau(G(\xi))(2K_*)^m\prod_{v=1}^m w_{a_v}.
 \label{eq:E-cumulant-tree}
\end{equation}
\end{lemma}
\begin{proof}
Refine each block of a partition into its connected components in $G$, obtaining a connected-block partition $\rho\in\Pi_{\mathrm{conn}}(G)$, where $\Pi_{\mathrm{conn}}(G)$ denotes the set of partitions of $[m]$ whose blocks each induce a connected subgraph of $G$. Moment factorization allows all partitions with this refinement to be grouped together. Their combined coefficient is
\[
 \phi(G/\rho)=\sum_{\substack{F\subseteq E(G/\rho)\\F\text{ connected and spanning}}}(-1)^{|F|},
\]
where the quotient graph is simple. Indeed, partitions of its vertices can only group nonadjacent blocks; expanding this restriction over edge sets and summing partition coefficients cancels every disconnected edge set. The hard-core tree inequality gives $|\phi(G/\rho)|\leq\tau(G/\rho)$~\cite{fernandez2007cluster}. To obtain it, fix an edge ordering and partition connected spanning edge sets into intervals indexed by their Kruskal spanning trees. Each interval has alternating sum zero or $(-1)^{q-1}$ on $q$ vertices, so each tree contributes magnitude at most one.

For each block choose a fixed internal tree, and for each quotient edge fix a lifting edge in $G$. A pair consisting of $\rho$ and a quotient spanning tree then determines a spanning tree $T$ of $G$ and a subset of its edges, namely the internal block edges. This map is injective because the subset recovers the blocks and the remaining edges recover the quotient tree. Thus
\[
 \sum_{\rho\in\Pi_{\mathrm{conn}}(G)}\tau(G/\rho)\leq2^{m-1}\tau(G).
\]
The moment products have magnitude at most one, proving Eq.~\eqref{eq:E-abstract-tree}; disconnected graphs give zero. To obtain Eq.~\eqref{eq:E-cumulant-tree}, apply it to
$M(B)=A(\xi|_B)/\prod_{v\in B}(2K_*w_{a_v})$. The moment bound follows from Eq.~\eqref{eq:D-moment-bound}, and factorization is Lemma~\ref{lem:moment}.
\end{proof}

\begin{theorem}[Analyticity and truncation]
\label{thm:general-threshold}
For $|t|<T_{\mathrm{safe}}$, $Z(t)$ is nonzero and its logarithm with $L(0)=0$ is analytic. The series in Eq.~\eqref{eq:F-fullsum} converges absolutely, $|L(t)|\le n$, and
\begin{equation}
 |L(t)-L_{\le M}(t)|\le n2^{-M}.
 \label{eq:E-tree-tail}
\end{equation}
\end{theorem}
\begin{proof}
Let $\theta_1=1$ and $\theta_m=m^{m-2}$ for $m\ge2$. Root each labeled tree at vertex 1. Its root labels have total weight $W=\sum_aw_a\le n\kappa_{\mathrm{inc}}$. Given a parent label, the sum of weights of overlapping child labels is at most $k\kappa_{\mathrm{inc}}$. Eliminating leaves therefore gives
\[
 \sum_\xi\tau(G(\xi))\prod_vw_{a_v}
 \le \theta_m n\kappa_{\mathrm{inc}}(k\kappa_{\mathrm{inc}})^{m-1}.
\]
The tree bound and $m!\ge(m/e)^m$ imply
\begin{equation}
 \frac{|t|^m}{m!}\sum_\xi|C(\xi)|\le\frac{n}{2km^2}x^m,
 \qquad x=4ek\kappa_{\mathrm{inc}}K_*|t|.
 \label{eq:coefficient-bound}
\end{equation}
This estimate applies directly to the cumulants defined in Eq.~\eqref{eq:cumulant}.

For finite input, the Liouville expression in Eq.~\eqref{eq:S-liouville}, with each segment $e^{t\mathsf{L}_j}$, defines an entire function of complex $t$. It agrees with the physical signal on real time. Equation~\eqref{eq:coefficient-bound} defines an analytic cumulant sum $F$ for $x<1$, uniformly on compact subdisks. Lemma~\ref{lem:full-word} identifies the Taylor series of $e^F$ with that of $Z$. Analytic uniqueness gives $e^F=Z$ throughout this disk. Consequently $Z$ has no zeros there and $L=F$ is the branch with $L(0)=0$.

In the stated time window, $x<e/(8k)<1/2$. Summing Eq.~\eqref{eq:coefficient-bound} gives $|L|\le n$ and the tail bound~\eqref{eq:E-tree-tail}. For $\kappa_{\mathrm{inc}}=0$, the entire normalized signal is one.
\end{proof}

\section{Tree estimator and finite-precision implementation}
\label{app:algorithm}
The estimator uses the full list of layer-labeled terms. Its moment evaluation follows Eq.~\eqref{eq:ordered-moment}, so the construction covers any explicitly listed segment count $d$ (including a single segment), and the rescaling of Appendix~\ref{app:moments} evaluates unequal durations $t_1,\ldots,t_d$ at $s=1$ with weights $\tilde w_a=|t_j|w_a$ and cumulative strength $\Gamma$.

\subsection{Tree sampling of the truncated logarithm}

The estimator samples a tree together with the word it connects. Write $\mathcal A$ for the full layer-labeled term list, and define
\begin{equation}
 W=\sum_{a\in\mathcal A}w_a\leq n\kappa_{\mathrm{inc}},\quad
 r(a,b)=|S_a\cap S_b|,\quad
 D(a)=\sum_{x\in S_a}\sum_{b:x\in S_b}w_b\leq k\kappa_{\mathrm{inc}}.
 \label{eq:E-tree-masses}
\end{equation}
Let $\theta_1=1$ and $\theta_m=m^{m-2}$ for $m\geq2$. For a chosen cutoff $M$, the sampling procedure is:
\begin{enumerate}
\item Draw $m\in\{1,\ldots,M\}$ with $\pi_M(m)=2^{-m}/(1-2^{-M})$.
\item Draw a uniform labeled tree $T$ on $[m]$, rooted at vertex 1.
\item Draw the root term $a_1$ with probability $w_{a_1}/W$.
\item Visit children after their parents. Given parent term $a$, draw its child term $b$ with probability $w_b r(a,b)/D(a)$.
\end{enumerate}
The child probabilities sum to one. Repeated terms are allowed, so $D(a)>0$. Vertex order, rather than tree-traversal order, specifies the final word $\xi=(a_1,\ldots,a_m)$. Conditional on $m$, the joint proposal probability is
\begin{equation}
 Q_m(T,\xi)=\frac1{\theta_m}\frac{w_{a_1}}W
       \prod_{v\ne1}\frac{w_{a_v}r(a_{p(v)},a_v)}{D(a_{p(v)})},
 \label{eq:E-tree-proposal}
\end{equation}
where $p(v)$ is the parent vertex. The overlap graph $G(\xi)$ contains $T$ and is therefore connected. Correcting for the proposal probability and the number of trees that generate the same word gives the ideal random variable
\begin{equation}
 Y=\frac{t^m C(\xi)}{m!\pi_M(m)\tau(G(\xi))Q_m(T,\xi)}.
 \label{eq:E-tree-estimator}
\end{equation}
For a fixed $\xi$, every spanning tree of $G(\xi)$ has positive proposal probability. Summing over exactly $\tau(G(\xi))$ such trees gives
\begin{equation}
 \mathbb EY=\sum_{m=1}^M\sum_{\xi\in\mathcal A^m}\sum_{\substack{T\text{ spanning}\\\text{tree of }G(\xi)}}
             \frac{t^m C(\xi)/m!}{\tau(G(\xi))}
            =L_{\le M}(t).\label{eq:E-tree-unbiased}
\end{equation}
Different trees need not have equal probabilities. The use of a tree-count correction follows the estimator mechanism of Ref.~\cite[Sec.~6.1, Lemma~32]{PZC2026}; the proposal above applies it to the normalized ordered commutator moments.

\subsection{Sample complexity and polynomial runtime}
\label{sec:sample-complexity}

In the importance weight, Eq.~\eqref{eq:E-cumulant-tree} cancels $\tau(G(\xi))$. The remaining factors satisfy $r(a,b)\geq1$ on each sampled edge, $W\leq n\kappa_{\mathrm{inc}}$, and $D\leq k\kappa_{\mathrm{inc}}$. Using $m!\geq(m/e)^m$ therefore gives
\begin{equation}
 |Y|\leq\frac{n}{2km^2}\frac{x^m}{\pi_M(m)}
       \leq\frac{n}{2km^2}(2x)^m\leq n,\qquad
 x=4e k\kappa_{\mathrm{inc}}K_*|t|<\frac e{8k}<\frac12.
 \label{eq:E-tree-envelope}
\end{equation}
Here $x<e/(8k)$ uses $|t|<T_{\mathrm{safe}}$, while the tail bound~\eqref{eq:E-tree-tail} and envelope $|Y|\le n$ already hold throughout $x<1/2$.

For additive log precision $\varepsilon\in(0,1)$, choose the least integers $M\geq1$ and $\ell$ satisfying $2^M\geq4n/\varepsilon$ and $2^\ell\geq8/\delta$, and set
\begin{equation}
 N=\left\lceil36n^2\varepsilon^{-2}\ell\right\rceil.\label{eq:E-tree-N}
\end{equation}
The average of $N$ independent ideal samples has statistical error at most $\varepsilon/3$, except with probability
\[
 4\exp[-N\varepsilon^2/(36n^2)]\leq\delta/2,
\]
by applying Hoeffding's inequality to real and imaginary parts. The tail is at most $\varepsilon/4$. The remaining error and failure budgets cover finite arithmetic and random-bit truncation in Sec.~\ref{sec:F-bits}.

To evaluate one sample, compute all $A(\xi|_B)$ on at most $km$ qubits. Let $C_\xi(B)=C(\xi|_B)$. The moment--cumulant recurrence gives
\begin{equation}
 C_\xi(B)=A(\xi|_B)-\sum_{\substack{\varnothing\ne D\subsetneq B\\\min B\in D}}
               C_\xi(D)A(\xi|_{B\setminus D}).\label{eq:E-tree-DP}
\end{equation}
This subset recurrence costs $O(3^m)$ rational operations. The matrix-tree theorem computes $\tau(G(\xi))$ by exact elimination on a Laplacian cofactor, in polynomial time in $m$. A dense local-matrix implementation costs at most $2^{(3k+1)m}\poly(m,d,k)$ arithmetic operations for all subset moments. The moment calculation applies all $d$ channel layers on the active sites.

\paragraph*{A sharper a priori truncation bound.}
Equation~\eqref{eq:coefficient-bound} gives
\[
 \frac{|t|^m}{m!}\sum_\xi|C(\xi)|\le\frac{n}{2km^2}x^m,
 \qquad x=4e k\kappa_{\mathrm{inc}}K_*|t|.
\]
Set the rational upper bound $y=12k\kappa_{\mathrm{inc}}K_*|t|\ge x$. Whenever $y<1$ (in particular, for $|t|<T_{\mathrm{safe}}$), any integer cutoff $M\ge1$ satisfying
\begin{equation}
 \frac{n}{2k}\frac{y^{M+1}}{1-y}\le\varepsilon/4
 \label{eq:adaptive-cutoff}
\end{equation}
controls the truncation error. When $x<1/2$, one may choose the smaller of this cutoff and the generic one in Eq.~\eqref{eq:E-tree-tail} before sampling. The proposal and all sample weights are then defined with the chosen $M$; the envelope and polynomial cost remain valid.

\subsection{Finite inputs, random bits, and reconstruction}
\label{sec:F-bits}
We give a finite implementation to make the bit complexity in Theorem~\ref{thm:general-main} explicit, including its polynomial dependence on an explicitly listed growing segment count $d$. The rational input model and computable upper bounds are specified in Appendix~\ref{app:model}. Composing the $d$ explicit rational $4\times4$ local channel matrices $\Ecal_{j,i}$ produces $\Bcal_i(\rho_i)$, the nonzero rational local baselines $\mu_{0,i}$, and the normalized boundary operators $Q_i$ with bit lengths $O(dB_{\mathrm{in}})$; hence all local normalized matrices, channel matrices, and rescaled terms $\tilde h_a=t_jh_a$ have bit length $B'$ polynomial in $B_{\mathrm{in}},n,d,k$.

Let $D_0$ be a common denominator for these local matrices and the term matrices; its bit length is polynomial in $B_{\mathrm{in}},n,d,k$. A restricted moment with $b$ insertions is evaluated only on its active set $U$, $|U|\leq kb$. It contains $b$ commutators, $d|U|$ local channels, and at most $2|U|$ input and output factors. Its denominator therefore divides
\[
 D_0^{s_0 b},\qquad s_0=(d+2)k+1.
\]
Here local channel entries, including any depolarizing factors of $1/2$, are included in $D_0$. Products of block moments in a cumulant of order $m$ all have denominators dividing $D_0^{s_0m}$. Matrix sums, partition coefficients, and the subset recurrence increase numerator bit lengths only polynomially in $B',d,k,m$ (the number of partitions has logarithm $O(m\log m)$). Exact rational evaluation of the moments and cumulants is therefore feasible at the arithmetic-operation cost stated in Appendix~\ref{sec:sample-complexity}, multiplied by a polynomial bit cost. The matrix-tree determinant is an integer with $O(m\log m)$ bits. The rational proposal factors and $t^m$ have polynomial bit length as well.

The order distribution has integer weights $2^{M-m}$ and denominator $2^M-1$. A uniform labeled tree is generated by a uniform Pr\"ufer word, with the one- and two-vertex cases treated directly. Root and child terms are selected from their exact rational cumulative distributions. Uniform sampling of an integer in $\{0,\ldots,D-1\}$ uses $\lceil\log_2D\rceil$ fair bits and rejects values at least $D$; each attempt succeeds with probability at least $1/2$. Across $N$ samples there are at most $J=N(2M+2)$ such calls. Cap each rejection loop at
\[
 R=\left\lceil\log_2(2J/\delta)\right\rceil
\]
attempts and return a fixed output on failure. Coupling to the unbounded exact sampler shows that the probability of any cap being reached is at most $J2^{-R}\leq\delta/2$, even for adaptively chosen denominators. Unbiasedness is asserted for the ideal sampler; the capped implementation inherits its guarantee through this coupling.

Round the real and imaginary parts of each exactly computed $Y$ to the nearest points of a common grid of spacing at most $\varepsilon/12$. The complex rounding error of each sample is less than $\varepsilon/12$, and accumulation on this grid uses polynomially many bits. Together with the tail $\varepsilon/4$ and statistical error $\varepsilon/3$, the total error is less than $\varepsilon$. Statistical failure and rejection-cap failure sum to at most $\delta$.

For clarity, if $L_H$ is the number of listed Hamiltonian terms, an implementation by scanning this list has total bit cost bounded by
\begin{equation}
 T_{\mathrm{setup}}+N\,\poly(B',d,k,M,\log N,\log\delta^{-1},\log\varepsilon^{-1})
 \left[2^{(3k+1)M}+3^M+M^3+ML_H\right].
 \label{eq:F-bit-cost}
\end{equation}
Preprocessing, including the rational weight sums, is polynomial in the explicit input length. Substituting the values of $M,N$ gives
$\poly(B_{\mathrm{in}},n,d,k,\log\delta^{-1})(n/\varepsilon)^{O(k+1)}$.

Let $\zeta\in(0,1)$ denote the relative tolerance in Theorem~\ref{thm:general-main}. Run the log estimator with additive tolerance $\varepsilon=\zeta/4$. On success, $|\widehat L-L|\leq\zeta/4$ and $|L|\leq n$. Set the output to a fixed value if either component of $\widehat L$ exceeds $n+1$ in absolute value; this does not affect the success event. Otherwise $|\widehat L|\leq2(n+1)$, and a Taylor approximation to $e^{\widehat L}$ can achieve absolute error
$\zeta/(4\cdot3^{n+1})$ with polynomial bit cost. Explicitly, put $A=2(n+1)$ and choose a Taylor degree $q$ with $q+1\geq6A$ and $2^{-q}\leq\zeta/(4\cdot3^{n+1})$. The tail is bounded by
\[
 \sum_{r>q}\frac{A^r}{r!}\leq\frac{2A^{q+1}}{(q+1)!}\leq2^{-q},
\]
using $e<3$. Thus $q=O(n+\log\zeta^{-1})$ suffices, and the finite Taylor sum can be evaluated by rational arithmetic. Since $|e^{\widehat L}|\geq e^{-(n+1)}$, this is relative error at most $\zeta/4$. Multiplying by the exactly computed rational $\mu_0$ then gives relative error at most
\[
 (1+\zeta/4)e^{\zeta/4}-1\leq\zeta.
\]
Substituting $\varepsilon=\zeta/4$ into the bit cost above gives Eq.~\eqref{eq:main-poly-runtime} with relative tolerance $\zeta$. For $t=0$ or $\kappa_{\mathrm{inc}}=0$, return $L=0$ and $\mu=\mu_0$ directly.

\section{Sparse inputs and output sampling}
\label{app:extensions}
This appendix proves two extensions of the main framework: termwise mean estimation for sparse superpositions of computational-basis states (Appendix~\ref{sec:F-sparse-examples}) and approximate output sampling via site-anchored conditional log-ratios (Appendix~\ref{sec:sampling-proof}).

\subsection{Sparse inputs}
\label{sec:F-sparse-examples}
\begin{corollary}[Sparse computational-basis input states]
\label{cor:sparse-input}
Let $|\psi\rangle=\sum_{z\in S}a_z|z\rangle$ be normalized with rational complex amplitudes and $s=|S|=\poly(n)$. For every ordered pair $(x,y)$ with $a_x\overline{a_y}\ne0$, assume
\[
 \mu_{0,i}^{xy}:=\Tr[O_i\Bcal_i(|x_i\rangle\langle y_i|)]\ne0
 \quad\text{for all }i,
\]
and let $K\geq\max\{1,\max_{i,x,y}\|O_i/\mu_{0,i}^{xy}\|\}$ be a common upper bound. For explicitly listed segment durations $t_1,\ldots,t_d\in\mathbb{Q}$ satisfying $32k^2K_*\Gamma<1$ (in the equal-duration case, $|t|<T_{\mathrm{safe}}$) and rational $\varepsilon,\delta\in(0,1)$, its mean $\mu_\psi$ can be estimated to additive error $\varepsilon$ and failure probability $\delta$ in polynomial bit time in $B_{\mathrm{in}},n,d,\varepsilon^{-1},\log\delta^{-1}$ for fixed $k$. A relative-error guarantee for rational $\zeta\in(0,1)$ additionally holds when a rational upper bound on the cancellation ratio
\[
 \overline C\geq
 \frac{\sum_{x,y\in S}|a_x\overline{a_y}\,\mu_{xy}|}{|\mu_\psi|},
 \qquad \mu_{xy}=\Tr[O\mathcal C(|x\rangle\langle y|)],
\]
is supplied, is polynomially bounded in the input size, and $\mu_\psi\ne0$.
\end{corollary}

For Corollary~\ref{cor:sparse-input}, take $S=\{z:a_z\ne0\}$ and write $s=|S|$ and $\mu_{xy}=\Tr[O\mathcal C(|x\rangle\langle y|)]$. Each local dyad has trace norm one, so the same moment proof applies under the stated termwise baseline and common-window conditions. Trace-norm contractivity gives $|\mu_{xy}|\leq1$, while normalization of $|\psi\rangle$ gives $\sum_{x,y}|a_xa_y|\leq s$. Estimating all $s^2$ dyad means to relative error $\varepsilon/(2s)$ and failure probability $\delta/s^2$, then summing with the rational coefficients, gives additive error at most $\varepsilon$ with probability $1-\delta$. If a supplied upper bound $\overline C\geq\sum_{x,y}|a_xa_y\mu_{xy}|/|\mu_\psi|$ is available, termwise relative error $\zeta/(2\overline C)$ gives relative error at most $\zeta$ for the sum. This additional bound controls cancellation.

For an explicit sparse entangled input with repeated depolarization, $0\le p<1$, take $n\geq2$,
\[
 |\psi\rangle=\frac35|0^n\rangle+\frac45|1^n\rangle,\qquad
 O_i=\frac{I+X_i}{2},\qquad \lambda=(1-p)^d.
\]
The four ordered dyads have local baselines
\begin{equation}
 \mu_{0,i}^{00}=\mu_{0,i}^{11}=\frac12,\qquad
 \mu_{0,i}^{01}=\mu_{0,i}^{10}=\frac\lambda2.
 \label{eq:F-sparse-positive}
\end{equation}
Thus $K=2/\lambda$ is a common upper bound, and Corollary~\ref{cor:sparse-input} estimates this entangled-state signal for every Hamiltonian satisfying its time condition. Even the single-site rotation $H=Z_1$ at $d=1$ gives a dynamical example:
\[
 \mu_\psi(t)=2^{-n}\left[1+\frac{24}{25}(1-p)^n\cos(2t)\right].
\]
The diagonal terms contribute $2^{-n}$ in total, and the off-diagonal terms retain the rotating coherence.

A complementary example explains the termwise condition. For one qubit with one depolarizing layer, take $|\psi\rangle=(3|0\rangle+4i|1\rangle)/5$, $H=X$, $O=Z$, and $d=1$. Both off-diagonal dyads have zero baseline, whereas the full signal is
\begin{equation}
 \mu_\psi(t)=\frac{1-p}{25}\left[-7\cos(2t)+24\sin(2t)\right].
 \label{eq:F-sparse-zero}
\end{equation}
Their coherence produces the sine term. This example shows why Corollary~\ref{cor:sparse-input} checks the baseline of every dyad with $a_x\overline{a_y}\ne0$: a zero baseline cannot justify dropping its dynamical contribution. By contrast, for identity channels computational-basis prefix projectors have zero local overlap with off-diagonal dyads, so Corollary~\ref{cor:sampling} assumes a product-state input to obtain uniform prefix normalization.

\subsection{Sequential output sampling via conditional log-ratios}
\label{sec:sampling-proof}
For Corollary~\ref{cor:sampling}, let $P(u)$ denote a prefix probability and use the observable $O_u=|u\rangle\langle u|\otimes I$ under the rescaled evolution $\mathcal C$ (evaluated at $s=1$ with the rescaled weights $\tilde w_a$ and cumulative incident strength $\Gamma$ of Appendix~\ref{app:moments}). At zero coherent time each measured site's local probability $p_{0,i}(z)=\langle z|\Bcal_i(\rho_i)|z\rangle$ is at least $b$, giving
\begin{equation}
 K_{\mathrm{pre}}=b^{-1}.
 \label{eq:F-prefix-baseline}
\end{equation}
For repeated depolarization, $b=[1-(1-p)^d]/2$ is an explicit choice. Unmeasured factors have overlap one. All prefix observables therefore share the admissible regime $32k^2K_{\mathrm{pre}}^k\Gamma<1$ (equivalently $|t|<T_{\mathrm{pre}}=b^k/(32k^2\kappa_{\mathrm{inc}})$ when $t_j=t$). Within this regime, every $P(u)$ is nonzero by Appendix~\ref{app:D} and positive for real physical durations.

Given a previously sampled prefix $u\in\{0,1\}^{j-1}$ on sites $1,\ldots,j-1$, write the conditional log-ratio for the next bit at site $j$ as
\begin{equation}
 \log\frac{P(u1)}{P(u0)}
 =\log\frac{p_{0,j}(1)}{p_{0,j}(0)}+\Delta_u,\qquad
 \Delta_u:=L_{u1}-L_{u0},
 \label{eq:cond-log-ratio}
\end{equation}
so the exact next-bit probability is $q_u:=P(u1)/P(u)=p_{0,j}(1)e^{\Delta_u}/[p_{0,j}(0)+p_{0,j}(1)e^{\Delta_u}]$. Because $O_{u1}$ and $O_{u0}$ differ only at site $j$, we estimate $\Delta_u$ directly via the site-anchored root-multiplicity mechanism below, adapting Ref.~\cite[Sec.~6.1, Lemmas~31--32]{PZC2026} to ordered dynamical moments with interleaved channels.

\begin{lemma}[Site-anchored conditional log-ratio estimator]
\label{lem:cond-log-ratio}
Assume $32k^2K_{\mathrm{pre}}^k\Gamma<1$ and fix a prefix $u\in\{0,1\}^{j-1}$. For each term $a=(\ell,S_a)$, set $\tilde h_a=t_\ell h_a$ and $\tilde w_a=|t_\ell|w_a$. For a word $\xi$ of rescaled terms, write $\Delta C(\xi):=C_{u1}(\xi)-C_{u0}(\xi)$. Let $\mathcal A_j:=\{a\in\mathcal A:j\in S_a\}$, $W_j:=\sum_{a\in\mathcal A_j}\tilde w_a\le\Gamma$, and $h_j(\xi):=|\{v\in[m]:j\in S_{a_v}\}|$.
\begin{enumerate}[label=(\roman*),leftmargin=2.2em]
\item Every word $\xi$ with $h_j(\xi)=0$ satisfies $\Delta C(\xi)=0$, including under arbitrary interleaved product channels.
\item If $W_j=0$, then $\Delta_u=0$ identically. If $W_j>0$, for any integer cutoff $M\ge1$ draw $m\in\{1,\ldots,M\}$ from $\pi_M(m)=2^{-m}/(1-2^{-M})$, a uniform root position $v_0\in[m]$, a uniform labeled tree $T$ on $[m]$ rooted at $v_0$, a root term $a_{v_0}\in\mathcal A_j$ with probability $\tilde w_{a_{v_0}}/W_j$, and child terms along $T$ away from $v_0$ with probabilities $\tilde w_b r(a,b)/\tilde D(a)$, where $\tilde D(a)=\sum_{x\in S_a}\sum_{b:x\in S_b}\tilde w_b\le k\Gamma$. Ordering vertices $1,\ldots,m$ gives a word $\xi$ with conditional proposal probability
\[
 Q_{m,j}(v_0,T,\xi)=\frac{1}{m\,\theta_m}\frac{\tilde w_{a_{v_0}}}{W_j}
 \prod_{v\ne v_0}\frac{\tilde w_{a_v}r(a_{p_T(v)},a_v)}{\tilde D(a_{p_T(v)})},
\]
and the random variable
\begin{equation}
 Y_j:=\frac{\Delta C(\xi)}{m!\,\pi_M(m)\,h_j(\xi)\,\tau(G(\xi))\,Q_{m,j}(v_0,T,\xi)}
 \label{eq:cond-estimator}
\end{equation}
is unbiased for the truncated difference $\Delta_{u,\le M}:=L_{u1,\le M}-L_{u0,\le M}$.
\item With $x:=4ekK_{\mathrm{pre}}^k\Gamma<e/(8k)<1/2$, every sample satisfies the $n$-independent bound
\begin{equation}
 |Y_j|\le\frac{(2x)^m}{km}\le1,
 \label{eq:cond-envelope}
\end{equation}
and the full difference obeys $|\Delta_u|\le1$ and the $n$-independent truncation tail
\begin{equation}
 |\Delta_u-\Delta_{u,\le M}|\le 2^{-M}.
 \label{eq:cond-tail}
\end{equation}
\end{enumerate}
\end{lemma}
\begin{proof}
For (i), if $h_j(\xi)=0$ then site $j$ is inactive in every restriction $\xi|_B$ ($B\subseteq[m]$). As in Lemma~\ref{lem:moment}, site $j$ contributes $\Tr[Q_j^{(z)}\Bcal_j(\rho_j)]=1$ for both $z\in\{0,1\}$, while all other sites carry identical operators under $O_{u0}$ and $O_{u1}$. Hence $A_{u1}(\xi|_B)=A_{u0}(\xi|_B)$ for every $B$, giving $C_{u1}(\xi)=C_{u0}(\xi)$ and $\Delta C(\xi)=0$.

For (ii), if $W_j=0$ no active term touches site $j$, so every $\Delta C(\xi)=0$ and $\Delta_u=0$. When $W_j>0$, a word $\xi$ with $h_j(\xi)\ge1$ and connected $G(\xi)$ can be generated by exactly $h_j(\xi)\tau(G(\xi))$ pairs $(v_0,T)$ (choosing any of the $h_j(\xi)$ positions touching $j$ as root together with any of the $\tau(G(\xi))$ spanning trees of $G(\xi)$), each with positive probability $Q_{m,j}(v_0,T,\xi)$. Dividing by $h_j(\xi)\tau(G(\xi))$ in Eq.~\eqref{eq:cond-estimator} therefore cancels the joint multiplicity (omitting $h_j(\xi)$ can introduce bias as early as second order), yielding $\mathbb EY_j=\sum_{m=1}^M\frac{1}{m!}\sum_{\xi\in\mathcal A^m}\Delta C(\xi)=\Delta_{u,\le M}$.

For (iii), the case $W_j=0$ is immediate. For $W_j>0$, applying Eq.~\eqref{eq:E-cumulant-tree} to $C_{u1}$ and $C_{u0}$ gives $|\Delta C(\xi)|\le 2^m\tau(G(\xi))(2K_{\mathrm{pre}}^k)^m\prod_{v=1}^m\tilde w_{a_v}$. Substituting $Q_{m,j}(v_0,T,\xi)$ cancels $\tau(G(\xi))$ and $\prod_v\tilde w_{a_v}$. Using $h_j(\xi)\ge1$, $r(a,b)\ge1$ on each sampled edge, $W_j\le\Gamma$, $\tilde D(a)\le k\Gamma$, $\theta_1=1$, $\theta_m=m^{m-2}$ ($m\ge2$), and $m!\ge(m/e)^m$, we obtain
\[
 |Y_j|\le h_j(\xi)|Y_j|\le\frac{m\,\theta_m}{m!}\frac{(4kK_{\mathrm{pre}}^k\Gamma)^m}{k\,\pi_M(m)}
 \le\frac{x^m}{km\,\pi_M(m)}\le\frac{(2x)^m}{km}\le1
\]
for $1\le m\le M$ (for $m=1$, $4K_{\mathrm{pre}}^k\Gamma=x/(ek)<x/k$), proving Eq.~\eqref{eq:cond-envelope}. For each $m\ge1$, take any cutoff $M\ge m$. Averaging over $Q_{m,j}$ and using the multiplicity count in (ii) gives
\[
 \frac{1}{m!}\sum_\xi|\Delta C(\xi)|
 \le\frac{1}{m!}\sum_\xi h_j(\xi)|\Delta C(\xi)|
 =\pi_M(m)\,\mathbb E[h_j(\xi)|Y_j|\mid m]
 \le\frac{x^m}{km}\le 2^{-m}.
\]
This bound is independent of the cutoff. Summing from $m=1$ gives $|\Delta_u|\le1$, and summing from $m=M+1$ gives Eq.~\eqref{eq:cond-tail}.
\end{proof}

\begin{table}[htbp]
\caption{Worst-case scaling for sequential output sampling under the common condition $32k^2K_{\mathrm{pre}}^k\Gamma<1$ and target total variation error $\nu\in(0,1)$ (with per-bit log tolerance $\eta=\Theta(\nu/n)$ and failure probability $\delta_0=\Theta(\nu/n)$).}
\label{tab:sampling-comparison}
\begin{ruledtabular}
\begin{tabular}{p{0.31\linewidth}p{0.31\linewidth}p{0.31\linewidth}}
Quantity & Two-prefix global estimation & Direct conditional log-ratio\\
\hline
Single-sample envelope & $|Y|\le n$ & $|Y_j|\le 1$\\
Sufficient cutoff per bit & $M=O(\log(n/\eta))$ & $M=O(\log(1/\eta))$\\
Worst-case tree samples per bit & $O(n^2\eta^{-2}\log(1/\delta_0))$ & $O(\eta^{-2}\log(1/\delta_0))$\\
Total tree samples ($n$ bits) & $\widetilde O(n^5/\nu^2)$ & $\widetilde O(n^3/\nu^2)$
\end{tabular}
\end{ruledtabular}
\end{table}

\paragraph*{Finite-precision proof of Corollary~\ref{cor:sampling}.}
For target total variation tolerance $\nu\in(0,1)$, sample bits $j=1,\ldots,n$ sequentially with per-bit parameters $\eta=\nu/n$, $\delta_0=\nu/(4n)$, and Bernoulli-draw failure tolerance $\beta=\nu/(4n)$. At step $j$ with prefix $u$, if $W_j=0$ set $\widehat q_u=p_{0,j}(1)/[p_{0,j}(0)+p_{0,j}(1)]$ exactly. Otherwise choose the least integers $M\ge1$ and $\ell_0\ge1$ satisfying $2^M\ge4/\eta$ and $2^{\ell_0}\ge4/\delta_0$, and draw $N_j=\lceil18\eta^{-2}\ell_0\rceil=O((n/\nu)^2\log(n/\nu))$ independent samples of $\Re Y_j$ using Lemma~\ref{lem:cond-log-ratio}. Since $\Delta_u$ is real and $|\Re Y_j|\le1$, Hoeffding's inequality bounds the ideal statistical error above $\eta/3$ by $2\exp(-N_j\eta^2/18)\le\delta_0/2$. Across $N_j$ samples there are at most $J_j=N_j(2M+3)$ bounded-integer draws (including the uniform root position $v_0\in[m]$); capping each rejection loop at $R_j=\lceil\log_2(2J_j/\delta_0)\rceil$ keeps rejection failure at most $\delta_0/2$. Rounding each exact rational $\Re Y_j$ to a grid of spacing at most $\eta/12$ adds less than $\eta/12$ error, so together with the tail $\eta/4$ we obtain $|\widehat\Delta_u-\Delta_u|\le\eta$ except with probability at most $\delta_0$.

Clamp $\widehat\Delta_u$ to $[-2,2]$ (preserving the error since $|\Delta_u|\le1$) and evaluate the rational Taylor sum $\widehat E_u=\sum_{r=0}^q\widehat\Delta_u^r/r!$ with $q=\max\{11,\lceil\log_2(32/\eta)\rceil\}=O(\log(n/\nu))$. Since $2\cdot2^{q+1}/(q+1)!\le2^{-q}\le\eta/32$ for $q\ge11$ and $e^{\widehat\Delta_u}\ge e^{-2}>1/8$, we have $|\widehat E_u/e^{\widehat\Delta_u}-1|\le\eta/4<1/4$ (in particular $\widehat E_u>0$), which gives $|\log\widehat E_u-\widehat\Delta_u|\le\frac43(\eta/4)=\eta/3$ and hence $|\log\widehat E_u-\Delta_u|\le\frac43\eta$ on success. Using the exact rational baselines $p_{0,j}(0),p_{0,j}(1)$ directly (avoiding any numerical logarithm), form the exact rational probability
\[
 \widehat q_u:=\frac{p_{0,j}(1)\widehat E_u}{p_{0,j}(0)+p_{0,j}(1)\widehat E_u}
 =\sigma\!\left(\log\frac{p_{0,j}(1)}{p_{0,j}(0)}+\log\widehat E_u\right),
\]
where $\sigma(\Lambda)=(1+e^{-\Lambda})^{-1}$ has $|\sigma'(\Lambda)|\le1/4$. Thus $|\widehat q_u-q_u|\le\frac14\cdot\frac43\eta=\eta/3=\nu/(3n)$ on success. Drawing the next bit from the exact rational Bernoulli distribution $\widehat q_u$ with capped rejection failure at most $\beta=\nu/(4n)$ yields a per-bit transition kernel differing from the exact conditional kernel by at most $\nu/(3n)+\delta_0+\beta=\frac56\nu/n$ uniformly over all prefixes $u$. Coupling all $n$ conditional kernels gives $\|\widehat p-p\|_{\mathrm{TV}}\le\frac56\nu\le\nu$. Across all $n$ bits, the total worst-case tree-sample count is $\sum_{j=1}^n N_j=\widetilde O(n^3/\nu^2)$ (Table~\ref{tab:sampling-comparison}), and since $M=O(\log(n/\nu))$ and $q=O(\log(n/\nu))$, the total bit complexity is polynomial in $B_{\mathrm{in}},n,d,\nu^{-1}$ for fixed $k$.

\section{Application details and numerical protocol}
\label{sec:application-details}
\subsection{Return and counting signals}
For a pure product input and $O_i=\rho_i$, each local baseline is one. The trace of $O U\rho_0U^\dagger$ equals the squared modulus of the return amplitude, proving Eq.~\eqref{eq:return-main} and its $K=1$ normalization bound. For positive counting effects, their eigenvalues lie in $[r,1]$, so $\mu_{0,i}\ge r$, $\|O_i\|=1$, and $K=r^{-1}$ is an admissible choice. Each outcome string has eigenvalue $r^{n-N_{\mathrm{exc}}}$, proving Eq.~\eqref{eq:count-main}. Multiplication by the known factor $r^{-n}$ preserves relative accuracy. The intensive log generating function has additive error $\varepsilon/n$ whenever $L$ has error $\varepsilon$.

For Eq.~\eqref{eq:main-model}, the first-order transitions out of $|0^n\rangle$ have amplitudes $-iht$ for each single flip and $-iJt/(j-i)^2$ for each pair flip. Their probabilities give
\begin{align}
 \log P_{\mathrm{return}}&=-(nh^2+J^2Q_n)t^2+O(nt^4),\label{eq:F-return-quad}\\
 \log(F_r/r^n)&=\left[nh^2(r^{-1}-1)+J^2Q_n(r^{-2}-1)\right]t^2+O(nt^4).\label{eq:F-count-quad}
\end{align}
Diagonal phases do not alter the quadratic probabilities. Real Hamiltonian matrices, a real input and diagonal observables make these signals even in $t$; the coefficient bound~\eqref{eq:coefficient-bound} gives a uniform $O(nt^4)$ remainder inside a fixed smaller disk when $\kappa_{\mathrm{inc}},K$ are bounded.

For $n=3$, $h=J=1$ and $r=1/2$, exact arithmetic gives fourth-order coefficients of $\log(F_r/r^n)$ equal to $1461/512$ for $U_2U_1$ and $-29259/512$ for $U_1U_2$. Their difference is $60$, confirming that the counting observable retains the noncommuting segment order. The return amplitude instead obeys
\[
 \langle0^n|U_2U_1|0^n\rangle
 =\langle0^n|(U_2U_1)^T|0^n\rangle
 =\langle0^n|U_1U_2|0^n\rangle,
\]
since each $U_j$ is complex symmetric. Both segments contribute to the quadratic response in Eqs.~\eqref{eq:F-return-quad} and~\eqref{eq:F-count-quad}, while the return amplitude is invariant under their reversal.

\subsection{Model parameters and a parity check}
\label{sec:F-model}
For the Hamiltonians in Eq.~\eqref{eq:main-model}, allow general $h,J>0$. With $k=d=2$, this belongs to Definition~\ref{def:S-wlr} with $D=1$, $\alpha=2$, onsite bound $h$, and pair-strength parameter $4J$, since $r^{-2}\leq4(1+r)^{-2}$ for $r\geq1$. Pauli weights can be chosen exactly. Let $H_q^{(2)}=\sum_{r=1}^qr^{-2}$, with $H_0^{(2)}=0$. The total incident strength over both segments is
\begin{equation}
 \kappa_n=2h+2J\max_i\left(H_{i-1}^{(2)}+H_{n-i}^{(2)}\right)
 \leq\overline\kappa=2h+8J.
 \label{eq:F-model-kappa}
\end{equation}
The maximum is attained at a central site: it is $2H_q^{(2)}$ for $n=2q+1$ and $H_{q-1}^{(2)}+H_q^{(2)}$ for $n=2q$. With depolarization of strength $p>0$ after each segment, prefix observables have $K_{\mathrm{pre}}=2/[p(2-p)]$, hence a uniform sufficient time threshold is
\begin{equation}
 T_{\mathrm{pre}}\geq\frac{p^2(2-p)^2}{512\overline\kappa}.
 \label{eq:F-model-window}
\end{equation}
For $h=J=1$ and $p=1/4$, we have $\overline\kappa=10$, $b=7/32$, $K_{\mathrm{pre}}=32/7$, and
\[
 \frac{p^2(2-p)^2}{512\overline\kappa}=\frac{49}{1310720}
 \simeq3.7384\times10^{-5}.
\]
Thus every per-layer time $|t|\leq1/30000$ lies strictly inside the short-time interval $|t|<T_{\mathrm{pre}}$, uniformly in chain length. The total coherent duration is $2|t|$. For the input $|0^n\rangle$, a prefix of length $r$ and Hamming weight $w$ has baseline $(25/32)^{r-w}(7/32)^w$, which is nonzero and has polynomial bit length. The term list has $n^2+n$ entries and requires $O(n^2\log n)$ bits for these fixed parameters. Substitution into Eq.~\eqref{eq:F-bit-cost} gives an explicit polynomial bit-complexity bound for mean estimation and sampling.

For $0\le p<1$ and the same depolarizing map after each segment, the model also gives an analytic global-signal check. Let $P=Z^{\otimes n}$ and retain the input $|0^n\rangle$. Since $[H_2,P]=0$ and $\Ecal^\dagger(P)=(1-p)^nP$, the normalized parity is
\begin{equation}
 Z_P(t)=\frac{\mu_P(t)}{(1-p)^{2n}}
       =\langle0^n|e^{iH_1t}P e^{-iH_1t}|0^n\rangle.
 \label{eq:F-parity-normalization}
\end{equation}
Define $s_i=\sum_{j\ne i}|j-i|^{-2}$, so $s_i\leq4$. A single spin flip changes the diagonal interaction energy by $-2Js_i$. Expanding the nested commutators through fourth order gives
\begin{align}
 Z_P(t)&=1-2nh^2t^2+
 \left[\left(2n^2-\frac{4n}{3}\right)h^4
       +\frac23h^2J^2\sum_i s_i^2\right]t^4+O_n(t^6),\notag\\
 \log Z_P(t)&=-2nh^2t^2+
 \left[\frac23h^2J^2\sum_i s_i^2-\frac43nh^4\right]t^4+O(nt^6).
 \label{eq:F-parity-response}
\end{align}
Here $O_n$ denotes a fixed-size Taylor remainder. For the logarithm, the uniform coefficient bound~\eqref{eq:coefficient-bound} makes the remainder $O(nt^6)$ on a fixed smaller disk inside the short-time parity interval $|t|<T_{\mathrm{safe}}$, with constants depending on the bounded local parameters. Odd orders vanish because $H_1$, $P$, and the initial state are real. At fourth order the independent-flip contributions give $(2n^2-4n/3)h^4$, while the single-flip energy shifts contribute $h^2\sum_i(2Js_i)^2/6$. Subtracting half the square of the second-order coefficient yields the second line.

The logarithm makes both the field response and the long-range interaction correction extensive: $\sum_i s_i^2=O(n)$. This provides a physical interpretation of the system-size-uniform time window and of the relative precision guaranteed for an exponentially small parity signal. For this readout $K=(1-p)^{-2}$, whereas output sampling uses $K_{\mathrm{pre}}=2/[1-(1-p)^2]$; the two bounds track the distinct local overlaps of parity and prefix measurements.

\subsection{Exact independent-spin control}
\label{sec:independent-spin}
\begin{figure}[htbp]
\centering\includegraphics[width=.96\linewidth]{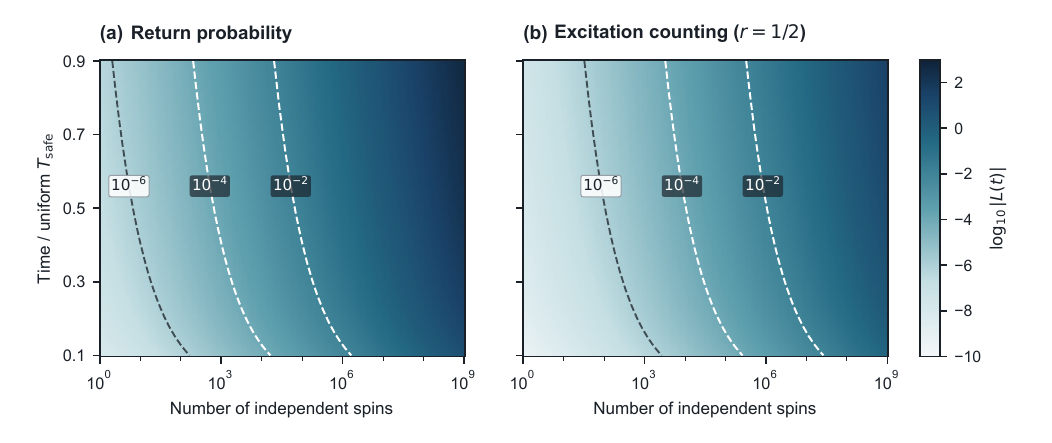}
\caption{Analytic independent-spin control for (a) return probability and (b) excitation counting ($r=1/2$). The color scale is $\log_{10}|L(t)|$, which equals the base-10 logarithm of the absolute log error incurred by the zero-order baseline approximation $L(0)=0$; contours mark $|L(t)|=10^{-6}$, $10^{-4}$ and $10^{-2}$. Size and time are varied in the exact $J=0$ formulas, using the interacting example's uniform $T_{\mathrm{safe}}$ time units, to quantify the accumulated response and precision requirements.}
\label{fig:scale}
\end{figure}

With $J=0$ the second segment adds only phases in the computational basis. Consequently,
\[
 P_{\mathrm{return}}(t)=\cos^{2n}(ht),\qquad
 F_r(t)/r^n=[1+(r^{-1}-1)\sin^2(ht)]^n.
\]
These formulas supply an independent control for the code and an analytic size--time--precision comparison. Figure~\ref{fig:scale} uses $h=1$, $r=1/2$, and the same uniform $T_{\mathrm{safe}}$ time units as the interacting example, so it isolates independent-spin accumulation without interaction correlations. The control is evaluated analytically at $J=0$.

\subsection{Larger-scale, higher-order tail, and one-second benchmarks}
\label{sec:pilot-benchmarks}
This subsection records the full protocol and ten-configuration results for the larger-scale benchmark in Sec.~\ref{sec:app-validation} and Fig.~\ref{fig:validation}, combining the inverse-square chain ($n=8,12$; $10\times10{,}000$ samples per algorithm) with the uniform all-to-all spin model ($n=32,64,128$; $10\times2{,}000$ samples per algorithm), where every pair $\{i,j\}$ in Eq.~\eqref{eq:main-model} carries weight $1/(n-1)$ ($h=J=1$, total incident strength $\kappa_{\mathrm{inc}}=4$). Both models use the $|0^n\rangle$ input and measure global return probability ($K=1$) and $r=1/2$ excitation counting ($K=2$). Each configuration is evaluated at two strictly guaranteed times satisfying $8ek\kappa_{\mathrm{inc}}K^k|t|<1$ ($x<1/2$), so the tail bound and sample envelope hold: the finite-$n$ conservative point $0.9/(128\kappa_{\mathrm{inc}}K^2)$ and a wider point $0.9/(374K^2)$ (inverse-square chain) or $0.9/(176K^2)$ (uniform all-to-all). Cutoffs $M$ are pre-selected from $ny^{M+1}/[4(M+1)^2(1-y)]\le2.5\times10^{-13}$ with $y=24\kappa_{\mathrm{inc}}K^2|t|$ at the wider time ($M=30$ for 12-qubit return; $M=36$ for 128-qubit counting).

The tail-sampling variant computes the exact analytic second-order term $L_2=c_2t^2$ directly and restricts tree importance sampling to even orders $4\le m\le M$ drawn from the normalized truncated $2^{-m}$ distribution with reweighted importance weights (odd log coefficients vanish identically for these real-symmetric models). All sampled words (including zero-cumulant and rare higher-order draws) are retained, with nested budgets $N\in\{100,1000,N_{\max}\}$ and exact $t^m$ reuse across the two time points within each seed. Both stochastic estimators operate on the explicit interaction list and site-adjacency lists without exploiting permutation symmetry. We accumulate the log estimate in exact rational arithmetic and convert the final estimate to 78-digit decimal arithmetic (the complementary 24-bit grid-rounding and exponential-reconstruction pipeline is verified separately in Appendix~\ref{sec:numerical-details}).

Independent exact rational references are constructed by full-Hilbert-space integer Hamiltonian action for $n=12$ and in the $(n+1)$-dimensional permutation-symmetric Dicke subspace for $n=32,64,128$. Propagating rigorous segmentwise Taylor remainder bounds through the normalized expectation value and logarithm gives total reference error bounds below $1.5\times10^{-20}$ across all 20 configuration--time pairs (at the wider time point, below $7\times10^{-30}$ for 12-qubit chain return and $1.8\times10^{-29}$ for 128-qubit all-to-all counting). Separate exact checks verify agreement between full-state and Dicke-subspace references at $n=4$ to below $1.1\times10^{-29}$ and match exhaustive order-4 tree expectations on two sites against exact cumulants ($-23/6$ for return and $-47/6$ for counting).

\begin{figure}[htbp]
\centering\includegraphics[width=.96\linewidth]{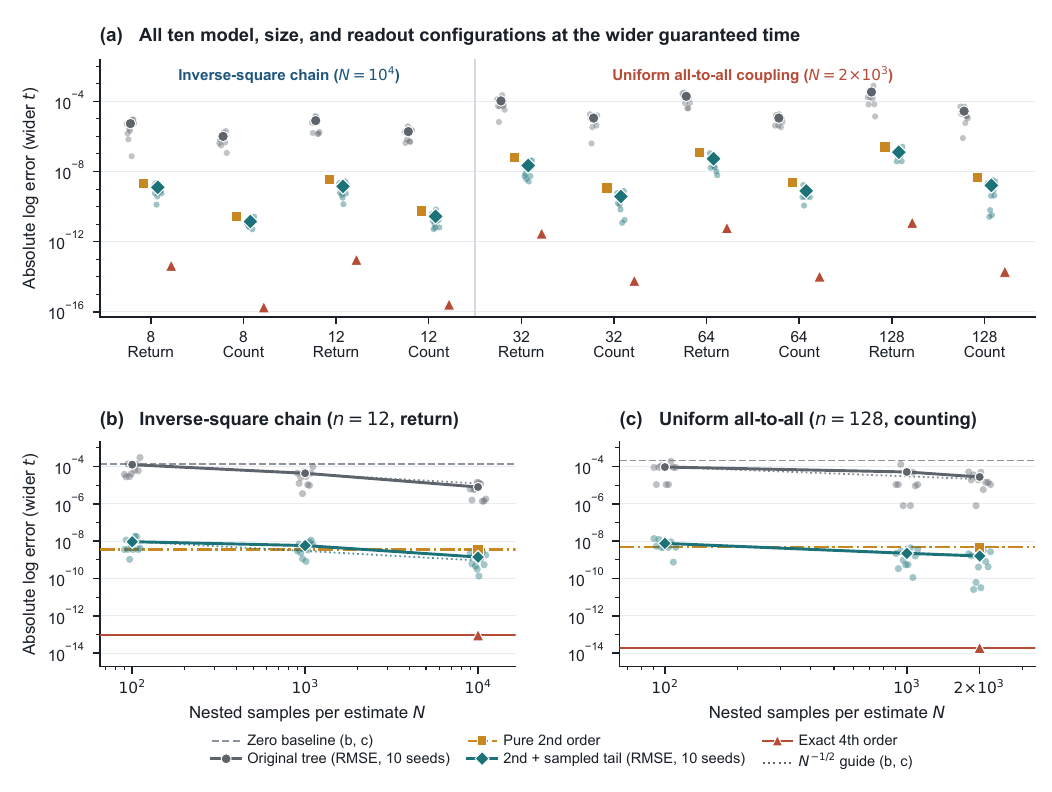}
\caption{Complete ten-configuration accuracy overview and nested sample-budget scaling at the wider guaranteed time. (a) Absolute log errors across all ten configurations (inverse-square chains at $n=8,12$ with $N=10^4$ and uniform all-to-all models at $n=32,64,128$ with $N=2\times10^3$; return and $r=1/2$ counting readouts), comparing the original tree estimator (ten runs and RMSE, charcoal circle), pure analytic second order (ochre square), second order plus sampled higher-order tail (ten runs and RMSE, teal diamond), and exact fourth order (terracotta triangle). (b,c) Nested sample-budget convergence ($N=100,1000,N_{\max}$) for the two main-text instances from Fig.~\ref{fig:validation}, with $N^{-1/2}$ reference slopes anchored to the $N=100$ RMSE. Across all ten configurations, sampling the higher-order tail lowers RMSE by $1.66\text{--}3.06\times$ relative to pure second order and by $2.7\times10^3\text{--}7.2\times10^4\times$ relative to original tree sampling, while deterministic fourth order remains the most accurate method in every instance.}
\label{fig:pilot-overview}
\end{figure}

Figure~\ref{fig:pilot-overview} summarizes all ten configurations and the nested sample-budget scaling of the two main-text benchmarks. To assess practical wall-clock tradeoffs, an independent one-second end-to-end experiment was run on the $n=8,12$ inverse-square chains at the wider time with fresh seeds, timing data-structure setup, exact coefficient evaluation or fixed-budget sampling (calibrated via separate warmup runs), and final log output (Table~\ref{tab:one-second-cost}). Deterministic fourth order (evaluated via explicit full-space integer Hamiltonian action) completes in $\sim3.4\text{ ms}$ ($n=8$) and $\sim71\text{ ms}$ ($n=12$) with errors $\le9.31\times10^{-14}$, outperforming both stochastic estimators at this budget and scale. All timings depend on hardware load and implementation; the tail-sampling results substantiate variance reduction by removing low-order sampling noise, while deterministic fourth order is preferred in these finite instances.

\begin{table}[htbp]
\caption{Independent one-second end-to-end wall-clock comparison on inverse-square chains ($n=8,12$) at the wider guaranteed time, with ten fresh seeds per method. Setup, evaluation or fixed-budget sampling, and log output are all timed; all ten completed runs enter the reported RMSE (including runs exceeding $1\text{ s}$, counted separately in the in-budget column).}
\label{tab:one-second-cost}
\begin{ruledtabular}
\begin{tabular}{lllcccc}
$n$ & Readout & Method & $N$ & Median time (s) & $\le1\text{ s}$ & RMSE / abs.\ err.\\\hline
8 & Return & Pure 2nd order & --- & $1.10\times10^{-5}$ & 10/10 & $2.07\times10^{-9}$\\
8 & Return & Exact 4th order & --- & $3.45\times10^{-3}$ & 10/10 & $4.23\times10^{-14}$\\
8 & Return & Original tree & 40,200 & $0.425$ & 10/10 & $2.71\times10^{-6}$\\
8 & Return & 2nd + sampled tail & 19,000 & $1.113$ & 3/10 & $5.92\times10^{-10}$\\[3pt]
8 & Count & Pure 2nd order & --- & $1.11\times10^{-5}$ & 10/10 & $2.73\times10^{-11}$\\
8 & Count & Exact 4th order & --- & $3.37\times10^{-3}$ & 10/10 & $1.83\times10^{-16}$\\
8 & Count & Original tree & 68,700 & $0.743$ & 8/10 & $3.91\times10^{-7}$\\
8 & Count & 2nd + sampled tail & 18,400 & $0.801$ & 8/10 & $8.06\times10^{-12}$\\[3pt]
12 & Return & Pure 2nd order & --- & $1.56\times10^{-5}$ & 10/10 & $3.59\times10^{-9}$\\
12 & Return & Exact 4th order & --- & $7.18\times10^{-2}$ & 10/10 & $9.31\times10^{-14}$\\
12 & Return & Original tree & 72,300 & $0.762$ & 9/10 & $3.91\times10^{-6}$\\
12 & Return & 2nd + sampled tail & 21,200 & $0.849$ & 6/10 & $1.56\times10^{-9}$\\[3pt]
12 & Count & Pure 2nd order & --- & $1.55\times10^{-5}$ & 10/10 & $5.62\times10^{-11}$\\
12 & Count & Exact 4th order & --- & $7.09\times10^{-2}$ & 10/10 & $2.65\times10^{-16}$\\
12 & Count & Original tree & 73,100 & $0.820$ & 9/10 & $7.00\times10^{-7}$\\
12 & Count & 2nd + sampled tail & 21,900 & $0.967$ & 5/10 & $2.46\times10^{-11}$\\
\end{tabular}
\end{ruledtabular}
\end{table}

\subsection{End-to-end finite-precision protocol (\texorpdfstring{$n\le8$}{n ≤ 8})}
\label{sec:numerical-details}
To verify the complete finite-precision bit-complexity pipeline of Theorem~\ref{thm:general-main}, a complementary suite evaluates eight model/readout configurations of Eq.~\eqref{eq:main-model} ($n=2,4,6,8$, return and $r=1/2$ counting readouts), with ten independent seeds each. The sample streams are shared by nested budgets and by the three time points described in the main text. Seed values and complete order, active-support, rational-weight and timing records are retained. Thus seed replications are the independent units used for the reported RMSE.

The cutoff is chosen from Eq.~\eqref{eq:adaptive-cutoff} before any draw, with additive log tolerance $\varepsilon=\varepsilon_{\log}=10^{-6}$. At the largest time point, $y=0.16875$ gives $M=8$ for $n=2,4,6$ and $M=9$ for $n=8$. The order distribution remains the normalized truncated $2^{-m}$ law. Exact rational local moments are evaluated by a sparse representation in computational-basis outer products for the stated Pauli terms; each cumulant calculation retains its subset table. This implements the estimator for these examples, while the theorem's dense-matrix construction covers general inputs. Every draw is evaluated at its sampled order.

The final program rounds each exact $Y$ to a common grid of spacing $2^{-24}$, sums integer numerators and reconstructs the signal by a finite rational exponential approximation. The saved outputs include ideal unrounded averages and final rounded estimates, so numerical implementation error is distinguishable from sampling and truncation errors. The mathematical theorem uses ideal fair bits; the reproducibility runs use a seeded pseudorandom generator.

The reference is computed independently in the full Hilbert space: exact rational Taylor coefficients through order 12 are propagated segment by segment and then evaluated using 70-digit arithmetic. With $W=\sum_aw_a$, a bound on the absolute signal remainder is
\[
 R_{12}\le e^{2W|t|}\frac{(2W|t|)^{13}}{13!}.
\]
For each rational $t$, let $z$ be the exact value of the normalized Taylor polynomial. The signal remainder divided by $|\mu_0|$ bounds $|Z(t)-z|$. A positive lower bound on $z$ minus this normalized remainder then gives the logarithmic truncation bound. To include the rounding of the saved reference, we also enclose $\log z$ using
\[
 \left|\log z-2\sum_{j=0}^{q-1}\frac{u^{2j+1}}{2j+1}\right|
 \le\frac{2|u|^{2q+1}}{(2q+1)(1-u^2)},\qquad u=\frac{z-1}{z+1}.
\]
With $q=20$ and a rational upper bound on the exponential in $R_{12}$, this includes both the evolution truncation and the rounding of the stored 70-digit reference. The total reference log error is below $6.4\times10^{-26}$ at all 24 points, smaller than the plotted fourth-order errors. Sparse matrix exponentials give an independent numerical cross-check. Exponential-output error bounds are checked at 200-digit precision.

We used OpenAI Codex to assist with the derivations, numerical implementation, and analysis of the simulation results. The correctness suite equates, in exact arithmetic, the sums of ordered cumulants, the exhaustive tree-proposal expectations and independent full-state coefficients through degree four on two sites for both readouts, with and without depolarization. It verifies proposal normalization and tree counts against enumeration. Additional exact checks for three evolution segments cover noncommuting operations, non-Pauli terms, amplitude damping, rotations and reset channels, including tests that detect reversed segment order and omitted channels in empty insertion segments. Independent-spin formulas, the interaction-dependent quadratic coefficients and the fourth-order reversal test supply application-specific checks.

Table~\ref{tab:timing} reports the recorded runtime and memory. For each model, typical 10,000-sample replicate times are approximately $0.4$--$0.6$ seconds, with process peak memory about $59$--$70$ MB in the recorded environment (Python 3.9, NumPy 1.23, SciPy 1.9, one BLAS thread). The sampling-stage times include recording and time rescaling; moment and cumulant caches are retained across the ten seeded runs. Reference calculations and final-output postprocessing are recorded separately. Small-size timings characterize this implementation; the polynomial bit bound follows from Eq.~\eqref{eq:F-bit-cost}.

\begin{figure}[htbp]
\centering\includegraphics[width=.96\linewidth]{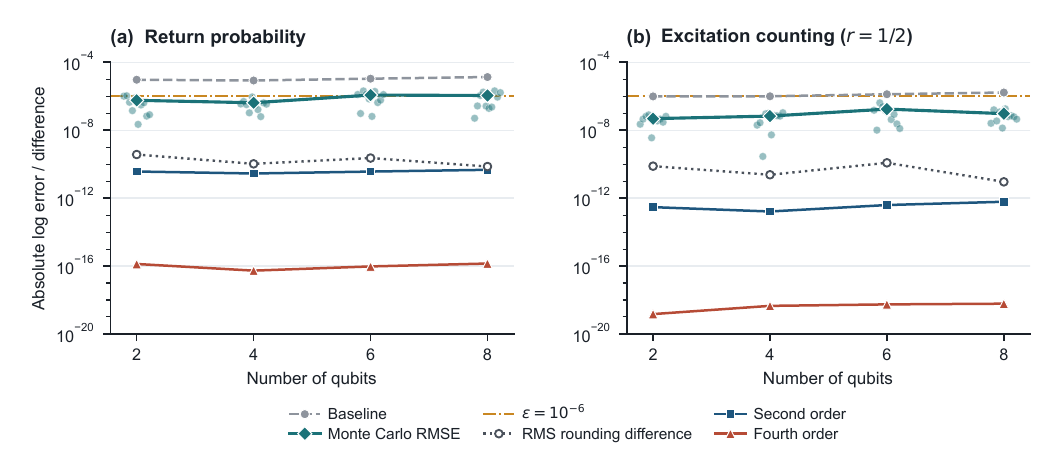}
\caption{Complete error and precision comparison at $t=0.9T_{\mathrm{safe}}$ for (a) return probability and (b) excitation counting ($r=1/2$) across system sizes $n=2,4,6,8$. Deterministic errors (baseline, second order, and fourth order) and Monte Carlo errors (ten 10,000-sample final-output runs shown as faint points, with their RMSE connected) are measured against the independent high-precision reference, alongside the target log tolerance $\varepsilon=\varepsilon_{\log}=10^{-6}$. Open circles show the RMS rounding difference between the final finite-precision and ideal unrounded estimates over the ten runs, isolating numerical implementation error from statistical and truncation errors. Faint Monte Carlo points are horizontally offset for visibility. Each point uses its own finite-$n$ strength and the corresponding physical time. Low-order logarithmic expansions are particularly accurate in these short-time instances.}
\label{fig:baseline}
\end{figure}

Figure~\ref{fig:baseline} compares the baseline, second- and fourth-order logarithmic expansions, and the complete estimator across all four system sizes.

The worst-case budget from Eq.~\eqref{eq:E-tree-N}, with $\varepsilon_{\log}=10^{-6}$ and $\delta=0.05$, ranges from $1.152\times10^{15}$ samples at $n=2$ to $1.8432\times10^{16}$ at $n=8$. The recorded experiment uses 10,000 samples per seed. Its empirical errors and success frequencies characterize this fixed budget; the theorem's confidence guarantee applies to the prescribed theoretical budget.

\begin{table}[htbp]
\caption{Sampling and recording cost per 10,000-sample replicate, with moment and cumulant caches retained across runs. Times are medians with the full range over ten seeds; memory is process peak resident set size (RSS) for the configuration. Final-output postprocessing is recorded separately.}
\label{tab:timing}
\begin{ruledtabular}
\begin{tabular}{ccccc}
$n$ & Return time (s) & Counting time (s) & Return RSS (MB) & Counting RSS (MB)\\\hline
2 & 0.431 [0.424, 0.487] & 0.440 [0.426, 0.473] & 58.5 & 58.6\\
4 & 0.513 [0.491, 0.596] & 0.514 [0.502, 0.604] & 63.0 & 63.0\\
6 & 0.548 [0.514, 0.591] & 0.539 [0.510, 0.603] & 67.4 & 67.2\\
8 & 0.568 [0.533, 0.615] & 0.563 [0.531, 0.614] & 69.8 & 69.7\\
\end{tabular}
\end{ruledtabular}
\end{table}

\FloatBarrier
\section{Comparison with related works}
\label{app:related}

The present work combines short-time connected expansions with recent tree estimators to obtain relative estimation and, under a uniform lower bound on zero-time single-site outcome probabilities, approximate output sampling for real-time dynamics with local channels. We first compare two concrete computations of $L(t)$, the logarithm of the normalized expectation value, and then identify the prior results underlying the construction.

Fix the explicit term list of length $L_H$, $k,d,\kappa_{\mathrm{inc}},K$, a time $|t|<T_{\mathrm{safe}}$, additive log tolerance $\varepsilon$, and failure tolerance $\delta$ (unequal durations $t_1,\ldots,t_d$ reduce to the same comparison at $s=1$ via the rescaled weights $\tilde w_a=|t_j|w_a$ and cumulative strength $\Gamma$ of Appendix~\ref{app:moments}). Both computations use the same exact ordered dynamical moments and the cutoff
\[
 M=\left\lceil\log_2(4n/\varepsilon)\right\rceil,
\]
whose tail is bounded in Eq.~\eqref{eq:E-tree-tail}. Directly summing the cumulants over all words of length at most $M$ gives a deterministic construction. There are at most $M\max\{2,L_H\}^M$ such words, and each cumulant is computable by the local-moment and subset procedure of Appendix~\ref{app:algorithm}. Tree sampling instead estimates this sum with the bounded random variable of Eq.~\eqref{eq:E-tree-estimator}. Table~\ref{tab:matched-comparison} records the costs at these common parameters.

\begin{table}[htbp]
\caption{Two constructions for $L(t)$, the logarithm of the normalized expectation value. The enumeration row is the direct construction described here; the sampling row implements the tree-estimator mechanism of Ref.~\cite{PZC2026} with the ordered dynamical moments proved in this work. Both use the same input and time window. Polynomial factors in input bit length and $M$ are suppressed in the table; Eq.~\eqref{eq:F-bit-cost} gives the sampling bit cost.}
\label{tab:matched-comparison}
\begin{ruledtabular}
\begin{tabular}{p{0.25\linewidth}p{0.43\linewidth}p{0.24\linewidth}}
Construction & Dominant computation & Logarithm guarantee\\
\hline
Full word enumeration & $\max\{2,L_H\}^{M}2^{O(kM)}$ & Deterministic error $\leq\varepsilon$\\[4pt]
Tree importance sampling & {\raggedright $N[2^{(3k+1)M}+3^M+M^3+ML_H]$,\newline with $N=O(n^2\varepsilon^{-2}\log(8/\delta))$\par} & Error $\leq\varepsilon$ with probability $1-\delta$
\end{tabular}
\end{ruledtabular}
\end{table}

After merging equal layer/support labels, $L_H\leq d\sum_{r=1}^k\binom nr$. For fixed $k$, the enumeration bound scales as $\max\{2,L_H\}^{O(\log(n/\varepsilon))}(n/\varepsilon)^{O(k)}$ (which is quasi-polynomial in $n/\varepsilon$ whenever $L_H=\poly(n)$), while tree sampling retains polynomial bit cost in $B_{\mathrm{in}},n,d,\varepsilon^{-1},\log\delta^{-1}$. This comparison isolates the benefit of sampling the connected sum: exact moment evaluation remains confined to $O(k\log(n/\varepsilon))$ sites. The moment bound~\eqref{eq:D-moment-bound} and ordered identity~\eqref{eq:F-fullsum} establish the dynamical guarantee; the uniform prefix bound~\eqref{eq:F-prefix-baseline} and site-anchored log-ratio cancellation (Lemma~\ref{lem:cond-log-ratio}) additionally enable output sampling with $\widetilde O(n^3/\nu^2)$ tree samples. The enumeration row is an upper bound for the specified direct construction.

Other simulation regimes exploit complementary structure. Bravyi, Gosset and Liu give quasi-polynomial-time sampling for peaked constant-depth gate circuits, with faster algorithms under geometric locality~\cite{bravyi2024classical}. Their sampling guarantee uses a shallow-gate representation and a peakedness promise, whereas the present theorem directly treats Hamiltonian evolution segments and exponentially small signals. For a fixed number of constant-time segments and bounded overlap degree, Wu et al.~\cite{wu2024efficient} give polynomial-time additive estimates for rank-one projectors on random stabilizer inputs. Their Pauli-observable guarantee averages over both the input and the observable. Our theorem gives relative estimates for specified product inputs and product operators with nonzero local baselines, permits growing overlap degree for sufficiently small cumulative incident strength, and handles arbitrary explicitly listed segment counts. Noisy-circuit algorithms and matrix-product-operator studies~\cite{Noh2020,aharonovPolynomialTimeClassicalAlgorithm2023,shaoSimulatingNoisyVariational2024,SchusterYao2025} depend on their gate, noise or ensemble assumptions. Approximate Markovianity and decay of conditional mutual information provide further sampling routes based on local conditional information~\cite{ZhangLeeJiangGopalakrishnan2025,LeeGhoshOhNohFeffermanJiang2025}. Recently, Nelson et al.\ constructed a polynomial-time statistical-mechanics sampler for geometrically local noisy unital circuits above a constant depth threshold $\Theta(p^{-1}\log p^{-1})$ using polymer expansions and depolarizing hypercontractivity~\cite{Nelson2026}. Our sampling corollary operates in the complementary small-$\Gamma$ regime for arbitrarily dense interactions (including noiseless dynamics) under a uniform positive lower bound on zero-time local outcome probabilities, directly estimating next-bit conditional log-ratios. Pauli-propagation methods also give average-case results for noiseless circuits~\cite{Angrisani2025}. Weakly interacting spin and fermionic systems have likewise been treated via abstract polymer expansions and tree-determinant cumulants~\cite{Chen2025Fermions,MannWaite2026}. Table~\ref{tab:coverage} summarizes the six routes closest to the present product-input, relative-estimation task; the following paragraphs give the corresponding reductions and conditions.

\subsection{Coverage at matched model and precision}
\begin{table}[htbp]
\caption{Coverage of the present model by six related routes. Intersections with a predecessor are distinguished from coverage of the full model. $D$ denotes spatial dimension and $\alpha$ the power-law exponent.}
\label{tab:coverage}
\begin{ruledtabular}
\begin{tabular}{p{.22\linewidth}p{.36\linewidth}p{.33\linewidth}}
Route & Established guarantee & Relation to the present task\\\hline
{\raggedright Wild--Alhambra~\cite{WildAlhambra2023}, Theorems 12--13\par} & {\raggedright Polynomial short-time logarithmic Loschmidt estimates; bounded overlap degree\par} & {\raggedright Covers bounded-degree return signals; dense summable interactions need a weighted bound\par}\\
{\raggedright Bravyi--Gosset--Movassagh (BGM)~\cite{BravyiGossetMovassagh2021}, Supplementary Theorem 2\par} & {\raggedright Polynomial relative estimates for near-identity product readouts in fixed gate depth; other branches use additive precision\par} & {\raggedright Covers its intersections; Hamiltonian segment count does not bound gate depth\par}\\
{\raggedright S\'anchez-Segovia--Schneider--Alhambra (SSA)~\cite{SSA2025}, published Theorems 2--3\par} & {\raggedright Quasi-polynomial logarithmic estimates for long-range generalized partition functions\par} & {\raggedright Direct baseline for return amplitudes; general product operators require a boundary-norm extension\par}\\
{\raggedright Putterman--Zlokapa--Cotler (PZC)~\cite{PZC2026}, Sec. 6.1\par} & {\raggedright Polynomial thermal estimators using cumulant trees and tree-count correction\par} & {\raggedright Supplies the mechanism; we establish its applicability to ordered real-time moments\par}\\
{\raggedright S\'anchez-Segovia--Alhambra~\cite{SAQMC2026}, Theorems 17, 23\par} & {\raggedright Polynomial polymer algorithm under square-root activity and local-sampling conditions; long-range application for $\alpha>kD$\par} & {\raggedright Natural polymer representation fails the square-root activity condition in part of the summable regime\par}\\
{\raggedright Coudron et al.~\cite{Coudron2026}, Theorem 1.1\par} & {\raggedright Polynomial additive output-probability estimates for bounded-fan-in constant-depth circuits, arbitrary connectivity\par} & {\raggedright Gate-depth and relative-precision requirements prevent a general direct application\par}
\end{tabular}
\end{ruledtabular}
\end{table}

\paragraph*{Return amplitudes and general product operators.}
If $A(t)=\langle\psi_0|U(t)|\psi_0\rangle$, then $\log P_{\mathrm{return}}=2\operatorname{Re}\log A$ on the branch at zero. An additive error $\eta$ in $\log A$ gives log-probability error at most $2\eta$ and relative error at most $e^{2\eta}-1$; choosing $\eta=\zeta/4$ suffices for relative tolerance $0<\zeta<1$. This reduction applies within each predecessor's own convergence interval. For $d$ equal-duration segments, Wild--Alhambra's Theorem 13 requires $d^2|t|<t_L^*$, and SSA's Theorem 2 requires $d^2|t|<\beta^*$, with their respective interaction-dependent radii; by contrast, our cumulative-strength condition $32k^2K_*\Gamma<1$ scales linearly with total integrated strength, so alternating two noncommuting Hamiltonians $d$ times for duration $T/d$ each obeys a single $d$-independent threshold. At a fixed fraction of their radii, their algorithms provide the stated polynomial and quasi-polynomial return estimates. Table~\ref{tab:matched-comparison} instead compares two constructions using our coefficient bound at the common time $|t|<T_{\mathrm{safe}}$.
For noiseless evolution with general product operators, $\mu_{0,i}=\Tr(O_i\rho_i)$, and vectorization gives local generators and boundary operators
\[
 G_a=I\otimes h_a-h_a^T\otimes I,\qquad
 B_i=|\rho_i\rangle\!\rangle\langle\!\langle O_i^\dagger|/\mu_{0,i}.
\]
With the Hilbert--Schmidt convention, the bra yields $\Tr(O_i A)$. One has $\Tr B_i=1$ and $\|B_i\|_1\le\sqrt2K$, but $B_i$ need not be positive. Factorization survives, and this norm bound gives the corresponding enumeration construction with constants for local dimension four. The local-channel model is treated by the ordered moments in Appendix~\ref{app:moments}.

\paragraph*{A direct test of the general polymer algorithm.}
We next test a natural polymer representation against the hypotheses of Ref.~\cite{SAQMC2026}. In version 2, Theorem 17 requires Conditions 3 and 14 and a perfect local polymer sampler, whose cost enters the runtime. Condition 3 controls a sum of square roots of absolute polymer weights. To examine that condition here, let $Z_B(t)$ be the normalized mean retaining only the interaction labels in a set $B$. Inclusion--exclusion defines subset weights
\[
 z(S)=\sum_{B\subseteq S}(-1)^{|S|-|B|}Z_B(t),\qquad
 |z(S)|\le\prod_{a\in S}(e^{2|t|K_*w_a}-1).
\]
Only words whose set of distinct labels is exactly $S$ survive, including all repeated occurrences of those labels. If $S$ splits into components with disjoint spatial supports, its weight factors over those components. M\"obius inversion gives $Z(t)=\sum_{S\subseteq\mathcal A}z(S)$, with $z(\varnothing)=1$. Equivalently, a polymer $S$ is a nonempty connected label subset of size $|S|$, two polymers are compatible when their spatial supports are disjoint, and $Z(t)$ is the sum of products of their weights over compatible collections. Each weight is evaluable on at most $k|S|$ sites, in $\exp[O(k|S|)]$ times a polynomial in input and absolute-precision bits. The singleton activities allow a direct comparison between the two summability requirements. Take noiseless input $|0^n\rangle$,
\[
 O_i=\frac{I+(X_i+Y_i)/3}{2},\qquad
 H=\sum_{e=\{x,y\}}J_eX_xX_y.
\]
Then $\mu_{0,i}=1/2$, so one may take $K=3/2$, and direct two-site evolution gives
\[
 z(\{e\})=-\frac29\sin(2tJ_e).
\]
On growing $D$-dimensional boxes, choose positive rational couplings $c_-r^{-\alpha}\le J_e\le c_+r^{-\alpha}$, where $r$ is the endpoint distance and $c_-,c_+>0$ are fixed. Dyadic rounding within a factor of two realizes these bounds with $O(\log n)$ bits per coupling for fixed $\alpha$. At a fixed sufficiently small positive rational $t$, $|\sin(2tJ_e)|$ is bounded above and below by constant multiples of $tJ_e$. Thus the square-root singleton sum at a bulk site scales as
$\sum_{r\lesssim n^{1/D}}r^{D-1-\alpha/2}$. All these singletons are incompatible with a fixed incident-edge polymer, so their divergent sum violates Condition 3 for $D<\alpha\le2D$. The incident strength remains uniformly bounded because $\alpha>D$. This gives a family with finite rational inputs to which our theorem applies at a common positive time, while this polymer representation fails the square-root activity condition.

For stronger decay, the remaining majorant and sampling conditions determine whether the same representation supports that algorithm. Lemma 11 truncates using an explicit majorant, and Condition 12 is imposed on that majorant rather than on each actual activity. The extension of the tree estimator to ordered dynamical moments proved here already supplies the polynomial result under the present incident-strength assumption, without these additional polymer-sampler hypotheses.

\paragraph*{Gate-circuit reductions.}
A direct pairwise Trotter construction for a dense interaction layer has $n-1$ incident edge gates at each site and needs at least $n-1$ disjoint-gate rounds per complete sweep. This natural construction does not preserve constant gate depth. Moreover, evolution error $\eta$ in operator norm gives only $O(\eta)$ mean-value additive error, whereas relative tolerance $\zeta$ can require $\eta=O(\zeta|\mu|)$. Substituting an exponentially small tolerance into an additive algorithm polynomial in inverse tolerance does not establish our relative guarantee. These calculations identify the depth and precision requirements of the stated reductions. BGM provides relative estimates for near-identity product readouts under its light-cone bounds. For output probabilities in the Coudron circuit model, a known inverse-polynomial lower bound $p_{\min}\le p$ converts additive precision $\zeta p_{\min}$ into relative precision $\zeta$ with polynomial cost. These are explicit subclasses where the predecessor guarantees meet the corresponding estimation task.

\end{document}